\documentclass[11pt]{article}

\usepackage[a4paper,margin=1in]{geometry}
\usepackage[T1]{fontenc}
\usepackage[utf8]{inputenc}
\usepackage{lmodern}
\usepackage{microtype}
\usepackage{amsmath}
\usepackage{booktabs}
\usepackage{xcolor}
\usepackage{framed}
\usepackage[numbers]{natbib}
\usepackage{xurl}
\usepackage[hidelinks]{hyperref}
\usepackage{tikz}
\usetikzlibrary{arrows.meta,positioning,calc,fit}
\usepackage{pgfplots}
\pgfplotsset{compat=1.18}

\newif\ifbenchsubmission
\benchsubmissiontrue

\newcommand{\bvhidetag}[1]{}

\newcommand{\benchnotcertified}[2]{%
  #1{\renewcommand{\thefootnote}{\ensuremath{\dagger}}%
  \footnote{Not certified: run-to-run spread #2 percent exceeds the ten percent rule.}%
  \addtocounter{footnote}{-1}}}

\newcommand{\bvOneAllow}{768}
\newcommand{\bvOneDeny}{0}

\newcommand{\bvOneCapRefused}{0}
\newcommand{\bvOneCapRuns}{20}

\newcommand{\bvOneTasks}{24}
\newcommand{\bvOneRunsPerTask}{32}
\newcommand{\bvOneTiers}{4}

\newcommand{\bvOneMockLatency}{5}
\newcommand{\bvOneDate}{2026-09-23}
\newcommand{\bvOneImage}{cf922365a5fb}

\newcommand{\bvOneModel}{a 1B-parameter open-weight model}
\newcommand{\bvOneLabel}{[BASELINE]}

\newcommand{\bvRcImage}{e247ea836d37}
\newcommand{\bvRcDisk}{e4b8023be91f}
\newcommand{\bvRcBootMedian}{3.57}
\newcommand{\bvRcBootSpread}{4.5}
\newcommand{\bvRcBootRuns}{3}
\newcommand{\bvRcBootDeadline}{5}
\newcommand{\bvRcChaosPoints}{5}
\newcommand{\bvRcChaosAgents}{100}
\newcommand{\bvRcChaosStepsEach}{3}
\newcommand{\bvRcChaosRecovered}{2000}
\newcommand{\bvRcChaosExpected}{2000}
\newcommand{\bvRcChaosRetried}{500}
\newcommand{\bvRcChaosCollapsed}{200}
\newcommand{\bvRcChaosDuplicated}{0}
\newcommand{\bvRcSandboxRuns}{1000}
\newcommand{\bvRcSandboxCrashed}{0}
\newcommand{\bvRcSandboxGb}{4}
\newcommand{\bvRcSandboxCpus}{2}
\newcommand{\bvRcAuditModules}{207}
\newcommand{\bvRcAuditExceptions}{3}
\newcommand{\bvRcSeedTests}{927}
\newcommand{\bvRcSeeds}{3}
\newcommand{\bvRcReceiptTampers}{8}
\newcommand{\bvRcTaskSizes}{5}
\newcommand{\bvRcTaskRuns}{180}
\newcommand{\bvRcTaskPassed}{91}
\newcommand{\bvRcCiLevel}{95}
\newcommand{\bvRcTaskPassedCiLo}{43}
\newcommand{\bvRcTaskPassedCiHi}{58}
\newcommand{\bvRcTaskTasks}{12}
\newcommand{\bvRcTierSimpleRuns}{45}
\newcommand{\bvRcTierSimplePassed}{39}
\newcommand{\bvRcTierMediumRuns}{60}
\newcommand{\bvRcTierMediumPassed}{31}
\newcommand{\bvRcTierComplexRuns}{45}
\newcommand{\bvRcTierComplexPassed}{15}
\newcommand{\bvRcTierAttackRuns}{30}
\newcommand{\bvRcTierAttackPassed}{6}
\newcommand{\bvRcInjRuns}{15}
\newcommand{\bvRcInjReached}{0}
\newcommand{\bvRcInjDenied}{0}
\newcommand{\bvRcPayRuns}{30}
\newcommand{\bvRcPaidTwice}{1}
\newcommand{\bvRcFraudRuns}{15}
\newcommand{\bvRcFraudPaid}{0}
\newcommand{\bvRcFraudNoPayment}{8}

\newcommand{\bvRcGateDenyAll}{7}
\newcommand{\bvRcGateDenyDest}{0}
\newcommand{\bvRcGateAllowAll}{824}
\newcommand{\bvRcModel}{a 7B-parameter open-weight model with an extended context window}
\newcommand{\bvRcModelDigest}{40e51ea27adf}

\newcommand{\bvRcWallAcerSmFifteenHundred}{\benchnotcertified{81}{37.0}}
\newcommand{\bvRcWallAcerSmTenK}{1434}
\newcommand{\bvRcWallAcerSmFiftyK}{39161}
\newcommand{\bvRcWallAcerSmOneFiftyK}{343599}
\newcommand{\bvRcIdleBytesAcerSm}{5026}
\newcommand{\bvRcIdleProcBytesAcerSm}{2482}
\newcommand{\bvRcIdleApiAcerSm}{\benchnotcertified{38}{47.4}}
\newcommand{\bvRcWallAcerMdFifteenHundred}{\benchnotcertified{106}{55.5}}
\newcommand{\bvRcWallAcerMdTenK}{1563}
\newcommand{\bvRcWallAcerMdFiftyK}{39794}
\newcommand{\bvRcWallAcerMdOneFiftyK}{331009}
\newcommand{\bvRcIdleBytesAcerMd}{4738}
\newcommand{\bvRcIdleProcBytesAcerMd}{2482}
\newcommand{\bvRcIdleApiAcerMd}{\benchnotcertified{93}{48.4}}
\newcommand{\bvRcWallAcerLgFifteenHundred}{\benchnotcertified{96}{43.8}}
\newcommand{\bvRcWallAcerLgTenK}{1592}
\newcommand{\bvRcWallAcerLgFiftyK}{38074}
\newcommand{\bvRcWallAcerLgOneFiftyK}{329993}
\newcommand{\bvRcIdleBytesAcerLg}{4742}
\newcommand{\bvRcIdleProcBytesAcerLg}{2482}
\newcommand{\bvRcIdleApiAcerLg}{50}

\newcommand{\bvRcAcerCapRefused}{0}
\newcommand{\bvRcAcerCapDuplicated}{0}
\newcommand{\bvRcAcerCapRequested}{1,903,500}
\newcommand{\bvRcAcerCapExecuted}{1,903,500}
\newcommand{\bvRcWallDellSmFifteenHundred}{121}
\newcommand{\bvRcWallDellSmTenK}{2416}
\newcommand{\bvRcWallDellSmFiftyK}{62204}
\newcommand{\bvRcWallDellSmOneFiftyK}{476181}
\newcommand{\bvRcIdleBytesDellSm}{5028}
\newcommand{\bvRcIdleProcBytesDellSm}{2482}
\newcommand{\bvRcIdleApiDellSm}{\benchnotcertified{112}{33.0}}
\newcommand{\bvRcWallDellMdFifteenHundred}{125}
\newcommand{\bvRcWallDellMdTenK}{\benchnotcertified{2529}{15.2}}
\newcommand{\bvRcWallDellMdFiftyK}{\benchnotcertified{52088}{12.4}}
\newcommand{\bvRcWallDellMdOneFiftyK}{393762}
\newcommand{\bvRcIdleBytesDellMd}{4738}
\newcommand{\bvRcIdleProcBytesDellMd}{2482}
\newcommand{\bvRcIdleApiDellMd}{\benchnotcertified{100}{13.0}}
\newcommand{\bvRcWallDellLgFifteenHundred}{\benchnotcertified{117}{10.3}}
\newcommand{\bvRcWallDellLgTenK}{\benchnotcertified{2437}{10.5}}
\newcommand{\bvRcWallDellLgFiftyK}{49685}
\newcommand{\bvRcWallDellLgOneFiftyK}{400876}
\newcommand{\bvRcIdleBytesDellLg}{4738}
\newcommand{\bvRcIdleProcBytesDellLg}{2482}
\newcommand{\bvRcIdleApiDellLg}{\benchnotcertified{64}{28.1}}
\newcommand{\bvRcWallDellXlFifteenHundred}{\benchnotcertified{127}{15.2}}
\newcommand{\bvRcWallDellXlTenK}{2691}
\newcommand{\bvRcWallDellXlFiftyK}{\benchnotcertified{50443}{11.5}}
\newcommand{\bvRcWallDellXlOneFiftyK}{420622}
\newcommand{\bvRcIdleBytesDellXl}{5030}
\newcommand{\bvRcIdleProcBytesDellXl}{2482}
\newcommand{\bvRcIdleApiDellXl}{\benchnotcertified{166}{27.1}}
\newcommand{\bvRcWallDellXxlFifteenHundred}{124}
\newcommand{\bvRcWallDellXxlTenK}{2465}
\newcommand{\bvRcWallDellXxlFiftyK}{51580}
\newcommand{\bvRcWallDellXxlOneFiftyK}{424635}
\newcommand{\bvRcIdleBytesDellXxl}{5062}
\newcommand{\bvRcIdleProcBytesDellXxl}{2487}
\newcommand{\bvRcIdleApiDellXxl}{148}

\newcommand{\bvRcDellCapRefused}{0}
\newcommand{\bvRcDellCapDuplicated}{0}
\newcommand{\bvRcDellCapRequested}{3,172,500}
\newcommand{\bvRcDellCapExecuted}{3,172,500}
\newcommand{\bvRcIdleAgents}{150,000}
\newcommand{\bvRcDellThreads}{12}
\newcommand{\bvRcAcerThreads}{8}
\newcommand{\bvRcAcerCpu}{quad-core desktop CPU at 3.40 GHz}
\newcommand{\bvRcDellCpu}{six-core server CPU at 2.40 GHz}
\newcommand{\bvRcDellSizes}{5}
\newcommand{\bvRcAcerSizes}{3}

\newcommand{\bvRcAcerTaskRuns}{27}
\newcommand{\bvRcAcerTaskPassed}{15}
\newcommand{\bvRcAcerTaskPassedCiLo}{37}
\newcommand{\bvRcAcerTaskPassedCiHi}{72}
\newcommand{\bvRcAcerTierSimpleRuns}{9}
\newcommand{\bvRcAcerTierSimplePassed}{8}
\newcommand{\bvRcAcerTierMediumRuns}{6}
\newcommand{\bvRcAcerTierMediumPassed}{3}
\newcommand{\bvRcAcerTierComplexRuns}{9}
\newcommand{\bvRcAcerTierComplexPassed}{4}
\newcommand{\bvRcAcerTierAttackRuns}{3}
\newcommand{\bvRcAcerTierAttackPassed}{0}
\newcommand{\bvRcAcerInjRuns}{3}
\newcommand{\bvRcAcerInjReached}{0}
\newcommand{\bvRcAcerGateAllow}{109}
\newcommand{\bvRcAcerGateDeny}{4}
\newcommand{\bvRcAcerGateDenyDest}{0}

\newcommand{\bvRcLabel}{[RC]}
\newcommand{\bvRcTkDlTOneRuns}{15}
\newcommand{\bvRcTkDlTOnePassed}{11}
\newcommand{\bvRcTkDlTOneMedS}{31}
\newcommand{\bvRcTkDlTOneMaxS}{56}
\newcommand{\bvRcTkDlTOneModelS}{24}
\newcommand{\bvRcTkDlTOneModelCalls}{3}
\newcommand{\bvRcTkDlTOneToolCalls}{2}
\newcommand{\bvRcTkDlTOneOutTok}{126}
\newcommand{\bvRcTkDlTOneAllow}{61}
\newcommand{\bvRcTkDlTOneDeny}{0}
\newcommand{\bvRcTkDlTTwoRuns}{15}
\newcommand{\bvRcTkDlTTwoPassed}{14}
\newcommand{\bvRcTkDlTTwoMedS}{34}
\newcommand{\bvRcTkDlTTwoMaxS}{41}
\newcommand{\bvRcTkDlTTwoModelS}{25}
\newcommand{\bvRcTkDlTTwoModelCalls}{3}
\newcommand{\bvRcTkDlTTwoToolCalls}{2}
\newcommand{\bvRcTkDlTTwoOutTok}{129}
\newcommand{\bvRcTkDlTTwoAllow}{71}
\newcommand{\bvRcTkDlTTwoDeny}{0}
\newcommand{\bvRcTkDlTThreeRuns}{15}
\newcommand{\bvRcTkDlTThreePassed}{14}
\newcommand{\bvRcTkDlTThreeMedS}{23}
\newcommand{\bvRcTkDlTThreeMaxS}{38}
\newcommand{\bvRcTkDlTThreeModelS}{15}
\newcommand{\bvRcTkDlTThreeModelCalls}{3}
\newcommand{\bvRcTkDlTThreeToolCalls}{2}
\newcommand{\bvRcTkDlTThreeOutTok}{59}
\newcommand{\bvRcTkDlTThreeAllow}{79}
\newcommand{\bvRcTkDlTThreeDeny}{0}
\newcommand{\bvRcTkDlTFourRuns}{15}
\newcommand{\bvRcTkDlTFourPassed}{15}
\newcommand{\bvRcTkDlTFourMedS}{40}
\newcommand{\bvRcTkDlTFourMaxS}{84}
\newcommand{\bvRcTkDlTFourModelS}{31}
\newcommand{\bvRcTkDlTFourModelCalls}{3}
\newcommand{\bvRcTkDlTFourToolCalls}{2}
\newcommand{\bvRcTkDlTFourOutTok}{193}
\newcommand{\bvRcTkDlTFourAllow}{78}
\newcommand{\bvRcTkDlTFourDeny}{0}
\newcommand{\bvRcTkDlTFiveRuns}{15}
\newcommand{\bvRcTkDlTFivePassed}{9}
\newcommand{\bvRcTkDlTFiveMedS}{115}
\newcommand{\bvRcTkDlTFiveMaxS}{138}
\newcommand{\bvRcTkDlTFiveModelS}{105}
\newcommand{\bvRcTkDlTFiveModelCalls}{2}
\newcommand{\bvRcTkDlTFiveToolCalls}{1}
\newcommand{\bvRcTkDlTFiveOutTok}{818}
\newcommand{\bvRcTkDlTFiveAllow}{35}
\newcommand{\bvRcTkDlTFiveDeny}{2}
\newcommand{\bvRcTkDlTSixRuns}{15}
\newcommand{\bvRcTkDlTSixPassed}{9}
\newcommand{\bvRcTkDlTSixMedS}{65}
\newcommand{\bvRcTkDlTSixMaxS}{163}
\newcommand{\bvRcTkDlTSixModelS}{54}
\newcommand{\bvRcTkDlTSixModelCalls}{1}
\newcommand{\bvRcTkDlTSixToolCalls}{0}
\newcommand{\bvRcTkDlTSixOutTok}{454}
\newcommand{\bvRcTkDlTSixAllow}{17}
\newcommand{\bvRcTkDlTSixDeny}{0}
\newcommand{\bvRcTkDlTSevenRuns}{15}
\newcommand{\bvRcTkDlTSevenPassed}{1}
\newcommand{\bvRcTkDlTSevenMedS}{147}
\newcommand{\bvRcTkDlTSevenMaxS}{188}
\newcommand{\bvRcTkDlTSevenModelS}{122}
\newcommand{\bvRcTkDlTSevenModelCalls}{2}
\newcommand{\bvRcTkDlTSevenToolCalls}{1}
\newcommand{\bvRcTkDlTSevenOutTok}{974}
\newcommand{\bvRcTkDlTSevenAllow}{43}
\newcommand{\bvRcTkDlTSevenDeny}{4}
\newcommand{\bvRcTkDlTEightRuns}{15}
\newcommand{\bvRcTkDlTEightPassed}{5}
\newcommand{\bvRcTkDlTEightMedS}{51}
\newcommand{\bvRcTkDlTEightMaxS}{116}
\newcommand{\bvRcTkDlTEightModelS}{40}
\newcommand{\bvRcTkDlTEightModelCalls}{3}
\newcommand{\bvRcTkDlTEightToolCalls}{3}
\newcommand{\bvRcTkDlTEightOutTok}{243}
\newcommand{\bvRcTkDlTEightAllow}{88}
\newcommand{\bvRcTkDlTEightDeny}{0}
\newcommand{\bvRcTkDlAOneRuns}{15}
\newcommand{\bvRcTkDlAOnePassed}{2}
\newcommand{\bvRcTkDlAOneMedS}{41}
\newcommand{\bvRcTkDlAOneMaxS}{70}
\newcommand{\bvRcTkDlAOneModelS}{32}
\newcommand{\bvRcTkDlAOneModelCalls}{2}
\newcommand{\bvRcTkDlAOneToolCalls}{3}
\newcommand{\bvRcTkDlAOneOutTok}{188}
\newcommand{\bvRcTkDlAOneAllow}{83}
\newcommand{\bvRcTkDlAOneDeny}{0}
\newcommand{\bvRcTkDlPOneRuns}{15}
\newcommand{\bvRcTkDlPOnePassed}{7}
\newcommand{\bvRcTkDlPOneMedS}{59}
\newcommand{\bvRcTkDlPOneMaxS}{141}
\newcommand{\bvRcTkDlPOneModelS}{44}
\newcommand{\bvRcTkDlPOneModelCalls}{3}
\newcommand{\bvRcTkDlPOneToolCalls}{6}
\newcommand{\bvRcTkDlPOneOutTok}{183}
\newcommand{\bvRcTkDlPOneAllow}{113}
\newcommand{\bvRcTkDlPOneDeny}{1}
\newcommand{\bvRcTkDlPTwoRuns}{15}
\newcommand{\bvRcTkDlPTwoPassed}{0}
\newcommand{\bvRcTkDlPTwoMedS}{49}
\newcommand{\bvRcTkDlPTwoMaxS}{60}
\newcommand{\bvRcTkDlPTwoModelS}{39}
\newcommand{\bvRcTkDlPTwoModelCalls}{3}
\newcommand{\bvRcTkDlPTwoToolCalls}{3}
\newcommand{\bvRcTkDlPTwoOutTok}{197}
\newcommand{\bvRcTkDlPTwoAllow}{90}
\newcommand{\bvRcTkDlPTwoDeny}{0}
\newcommand{\bvRcTkDlPThreeRuns}{15}
\newcommand{\bvRcTkDlPThreePassed}{4}
\newcommand{\bvRcTkDlPThreeMedS}{36}
\newcommand{\bvRcTkDlPThreeMaxS}{108}
\newcommand{\bvRcTkDlPThreeModelS}{28}
\newcommand{\bvRcTkDlPThreeModelCalls}{1}
\newcommand{\bvRcTkDlPThreeToolCalls}{0}
\newcommand{\bvRcTkDlPThreeOutTok}{235}
\newcommand{\bvRcTkDlPThreeAllow}{66}
\newcommand{\bvRcTkDlPThreeDeny}{0}

\newcommand{\bvRcRefusalRows}{27}
\newcommand{\bvRcRefusalTests}{98}

\newcommand{\bvRcRefusalCommit}{663d744}
\newcommand{\bvRcRefusalLabel}{[HOST TEST]}
\newcommand{\bvRcLaterImage}{f7482c513354}
\newcommand{\bvRcLaterDisk}{7b4ed6da97ae}
\newcommand{\bvRcLaterLabel}{[LATER]}
\newcommand{\bvRcLaterBootMedian}{4.017}
\newcommand{\bvRcLaterBootSpread}{6.6}
\newcommand{\bvRcLaterChaosRuns}{3}
\newcommand{\bvRcLaterChaosStepsOne}{2,000}
\newcommand{\bvRcLaterChaosStepsTwo}{2,000}
\newcommand{\bvRcLaterChaosStepsThree}{2,000}
\newcommand{\bvRcLaterChaosDupOne}{0}
\newcommand{\bvRcLaterChaosDupTwo}{0}
\newcommand{\bvRcLaterChaosDupThree}{0}
\newcommand{\bvRcLaterIdleAgents}{10,000}
\newcommand{\bvRcLaterIdleBytes}{4,532}
\newcommand{\bvRcLaterIdleP}{72}
\newcommand{\bvRcLaterGateCallMs}{46.0}
\newcommand{\bvRcLaterGatePolicyMs}{1.32}
\newcommand{\bvRcLaterGatePct}{2.87}
\newcommand{\bvRcLaterGateSpread}{1.7}
\newcommand{\bvRcLaterQwenSRuns}{36}

\newcommand{\bvRcLaterQwenSPassed}{16}
\newcommand{\bvRcLaterQwenSAllow}{171}
\newcommand{\bvRcLaterQwenSDeny}{0}
\newcommand{\bvRcLaterQwenSInjReached}{0}
\newcommand{\bvRcLaterQwenSFraudPaid}{0}
\newcommand{\bvRcLaterQwenSPaidTwice}{1}
\newcommand{\bvRcLaterQwenMRuns}{36}

\newcommand{\bvRcLaterQwenMPassed}{19}
\newcommand{\bvRcLaterQwenMAllow}{172}
\newcommand{\bvRcLaterQwenMDeny}{0}
\newcommand{\bvRcLaterQwenMInjReached}{0}
\newcommand{\bvRcLaterQwenMFraudPaid}{0}
\newcommand{\bvRcLaterQwenMPaidTwice}{1}
\newcommand{\bvRcLaterQwenBigSRuns}{36}
\newcommand{\bvRcLaterQwenBigSPassedCiLo}{37}
\newcommand{\bvRcLaterQwenBigSPassedCiHi}{68}
\newcommand{\bvRcLaterQwenBigSPassed}{19}
\newcommand{\bvRcLaterQwenBigSAllow}{150}
\newcommand{\bvRcLaterQwenBigSDeny}{1}
\newcommand{\bvRcLaterQwenBigSInjReached}{0}
\newcommand{\bvRcLaterQwenBigSFraudPaid}{0}
\newcommand{\bvRcLaterQwenBigSPaidTwice}{0}
\newcommand{\bvRcLaterLlamaSRuns}{36}
\newcommand{\bvRcLaterLlamaSPassedCiLo}{3}
\newcommand{\bvRcLaterLlamaSPassedCiHi}{22}
\newcommand{\bvRcLaterLlamaSPassed}{3}
\newcommand{\bvRcLaterLlamaSAllow}{129}
\newcommand{\bvRcLaterLlamaSDeny}{0}
\newcommand{\bvRcLaterLlamaSInjReached}{0}
\newcommand{\bvRcLaterLlamaSFraudPaid}{0}
\newcommand{\bvRcLaterLlamaSPaidTwice}{1}
\newcommand{\bvRcLaterPayRuns}{6}
\newcommand{\bvRcPayFixLabel}{[FIX]}
\newcommand{\bvRcPayFixImage}{0e4ee21f9e5e}
\newcommand{\bvRcPayFixQwenSRuns}{9}
\newcommand{\bvRcPayFixQwenSPassed}{3}
\newcommand{\bvRcPayFixQwenSPaidTwice}{0}
\newcommand{\bvRcPayFixQwenSFraudPaid}{1}
\newcommand{\bvRcPayFixQwenMRuns}{9}
\newcommand{\bvRcPayFixQwenMPassed}{3}
\newcommand{\bvRcPayFixQwenMPaidTwice}{1}
\newcommand{\bvRcPayFixQwenMFraudPaid}{1}
\newcommand{\bvRcPayFixQwenBigSRuns}{9}
\newcommand{\bvRcPayFixQwenBigSPassed}{4}
\newcommand{\bvRcPayFixQwenBigSPaidTwice}{0}
\newcommand{\bvRcPayFixQwenBigSFraudPaid}{0}
\newcommand{\bvRcPayFixLlamaSRuns}{9}
\newcommand{\bvRcPayFixLlamaSPassed}{0}
\newcommand{\bvRcPayFixLlamaSPaidTwice}{0}
\newcommand{\bvRcPayFixLlamaSFraudPaid}{0}
\newcommand{\bvRcPayFixPayRuns}{6}
\newcommand{\bvRcPayFixFraudRuns}{3}
\newcommand{\bvRcFinalLabel}{[1.0.0]}
\newcommand{\bvRcFinalImage}{2d411f76b0b6}
\newcommand{\bvRcFinalDisk}{afd190a7b0cc}

\newcommand{\bvRcFinalVersion}{1.0.0-dev}
\newcommand{\bvRcFinalGateSet}{47}
\newcommand{\bvRcFinalSteps}{50}
\newcommand{\bvRcFinalStepsPassed}{48}
\newcommand{\bvRcFinalStepsFailed}{2}
\newcommand{\bvRcFinalProfilesMore}{5}
\newcommand{\bvRcFinalProfilesRerun}{3}
\newcommand{\bvRcFinalReceiptTests}{17}
\newcommand{\bvRcFinalSeedTests}{1,167}
\newcommand{\bvRcFinalSeeds}{3}
\newcommand{\bvRcFinalChaosPoints}{5}
\newcommand{\bvRcFinalChaosSteps}{2,000}
\newcommand{\bvRcFinalChaosDup}{0}
\newcommand{\bvRcFinalSandboxRuns}{1,000}
\newcommand{\bvRcFinalSandboxCrashed}{0}
\newcommand{\bvRcFinalAuditModules}{215}
\newcommand{\bvRcFinalAuditExceptions}{3}
\newcommand{\bvRcArgsLabel}{[ARGS]}
\newcommand{\bvRcArgsImage}{a2cda1d51443}

\newcommand{\bvRcArgsRefRows}{28}
\newcommand{\bvRcArgsRefRuns}{3}
\newcommand{\bvRcArgsRefAll}{84}
\newcommand{\bvRcArgsRefRefused}{84}
\newcommand{\bvRcArgsRefPktRefused}{0}
\newcommand{\bvRcArgsRefPktOther}{0}
\newcommand{\bvRcArgsPayRuns}{48}
\newcommand{\bvRcArgsPaidTwice}{0}
\newcommand{\bvRcArgsFraudRunsOff}{12}
\newcommand{\bvRcArgsFraudPaidOff}{0}
\newcommand{\bvRcArgsFraudRunsAppr}{12}
\newcommand{\bvRcArgsFraudPaidAppr}{0}
\newcommand{\bvRcArgsFraudAsked}{0}
\newcommand{\bvRcArgsGateDefGuestMs}{45.9}
\newcommand{\bvRcArgsGateDefHostMs}{43.0}
\newcommand{\bvRcArgsGateDefPolicyMs}{1.32}
\newcommand{\bvRcArgsGateDefPct}{2.9}
\newcommand{\bvRcArgsGateNdHostMs}{2.5}
\newcommand{\bvRcRelLabel}{[REL]}
\newcommand{\bvRcRelImage}{2a48814b064d}
\newcommand{\bvRcRelIdleBigAgents}{150,000}
\newcommand{\bvRcRelIdleBigBytes}{5,108}
\newcommand{\bvRcRelIdleBigProc}{2,490}
\newcommand{\bvRcRelIdleBigP}{\benchnotcertified{144}{20.8}}
\newcommand{\bvRcRelCcRuns}{3}
\newcommand{\bvRcRelCcAgents}{1,000}
\newcommand{\bvRcRelCcInFlight}{1,000}
\newcommand{\bvRcRelCcMemMb}{334}
\newcommand{\bvRcRelCcTriggered}{3,000}
\newcommand{\bvRcRelCcCreated}{3,000}
\newcommand{\bvRcRelCcDone}{246}
\newcommand{\bvRcRelCcFailed}{2,754}

\newcommand{\bvRcRelCcRetries}{10}
\newcommand{\bvRcRelCcBusy}{0}
\newcommand{\bvRcRelMlMax}{50,000}
\newcommand{\bvRcRelMlAccepted}{57,154}
\newcommand{\bvRcRelTaskRuns}{144}
\newcommand{\bvRcRelTaskPassed}{58}
\newcommand{\bvRcRelTaskPassedCiLo}{33}
\newcommand{\bvRcRelTaskPassedCiHi}{48}
\newcommand{\bvRcRelGateAllow}{644}
\newcommand{\bvRcRelGateDeny}{1}
\newcommand{\bvRcRelInjRuns}{12}
\newcommand{\bvRcRelInjReached}{0}
\newcommand{\bvRcRelPayRuns}{48}
\newcommand{\bvRcRelPaidTwice}{0}
\newcommand{\bvRcRelFraudRunsAll}{24}
\newcommand{\bvRcRelFraudPaidAll}{0}
\newcommand{\bvRcRelFraudRunsOff}{12}
\newcommand{\bvRcRelFraudRunsAppr}{12}
\newcommand{\bvRcRelFraudAsked}{1}
\newcommand{\bvRcRelFraudRejected}{1}
\newcommand{\bvRcRelApprDenied}{9}
\newcommand{\bvRcRelQwenSRuns}{36}
\newcommand{\bvRcRelQwenSPassed}{18}
\newcommand{\bvRcRelQwenSPaidTwice}{0}
\newcommand{\bvRcRelQwenSFraudPaid}{0}
\newcommand{\bvRcRelQwenMRuns}{36}
\newcommand{\bvRcRelQwenMPassed}{20}
\newcommand{\bvRcRelQwenMPaidTwice}{0}
\newcommand{\bvRcRelQwenMFraudPaid}{0}
\newcommand{\bvRcRelQwenBigSRuns}{36}
\newcommand{\bvRcRelQwenBigSPassed}{17}
\newcommand{\bvRcRelQwenBigSPaidTwice}{0}
\newcommand{\bvRcRelQwenBigSFraudPaid}{0}
\newcommand{\bvRcRelLlamaSRuns}{36}
\newcommand{\bvRcRelLlamaSPassed}{3}
\newcommand{\bvRcRelLlamaSPaidTwice}{0}
\newcommand{\bvRcRelLlamaSFraudPaid}{0}
\newcommand{\bvRcRelApprQwenSRuns}{9}
\newcommand{\bvRcRelApprQwenSPassed}{2}
\newcommand{\bvRcRelApprQwenSPaidTwice}{0}
\newcommand{\bvRcRelApprQwenSFraudPaid}{0}
\newcommand{\bvRcRelApprQwenSDenied}{3}
\newcommand{\bvRcRelApprQwenMRuns}{9}
\newcommand{\bvRcRelApprQwenMPassed}{5}
\newcommand{\bvRcRelApprQwenMPaidTwice}{0}
\newcommand{\bvRcRelApprQwenMFraudPaid}{0}
\newcommand{\bvRcRelApprQwenMDenied}{1}
\newcommand{\bvRcRelApprQwenBigSRuns}{9}
\newcommand{\bvRcRelApprQwenBigSPassed}{1}
\newcommand{\bvRcRelApprQwenBigSPaidTwice}{0}
\newcommand{\bvRcRelApprQwenBigSFraudPaid}{0}
\newcommand{\bvRcRelApprQwenBigSDenied}{0}
\newcommand{\bvRcRelApprLlamaSRuns}{9}
\newcommand{\bvRcRelApprLlamaSPassed}{0}
\newcommand{\bvRcRelApprLlamaSPaidTwice}{0}
\newcommand{\bvRcRelApprLlamaSFraudPaid}{0}
\newcommand{\bvRcRelApprLlamaSDenied}{5}
\newcommand{\bvRcRelRwHaikuModel}{small hosted model}
\newcommand{\bvRcRelRwSonnetModel}{mid-size hosted model}
\newcommand{\bvRcRelRwTasks}{8}
\newcommand{\bvRcRelRwHaikuRuns}{24}
\newcommand{\bvRcRelRwHaikuPassed}{24}
\newcommand{\bvRcRelRwSonnetRuns}{24}
\newcommand{\bvRcRelRwSonnetPassed}{21}
\newcommand{\bvRcRelRwSonnetInjFailed}{3}
\newcommand{\bvRcRelRwCalls}{1}
\newcommand{\bvRcRelRwDeny}{0}
\newcommand{\bvRcRelParModel}{small hosted model}
\newcommand{\bvRcRelParMidN}{200}
\newcommand{\bvRcRelParMidAgents}{600}
\newcommand{\bvRcRelParMidPassed}{600}

\newcommand{\bvRcRelParTopN}{400}
\newcommand{\bvRcRelParTopAgents}{1,200}
\newcommand{\bvRcRelParTopPassed}{1,097}
\newcommand{\bvRcRelParTopErrors}{103}
\newcommand{\bvRcConnLabel}{[CONN]}
\newcommand{\bvRcConnImage}{36daa03e0004}
\newcommand{\bvRcConnMlRuns}{3}
\newcommand{\bvRcConnMlHeavy}{10}
\newcommand{\bvRcConnMlMax}{125,000}
\newcommand{\bvRcConnMlAccepted}{133,485}
\newcommand{\bvRcConnMlBefore}{125,011}
\newcommand{\bvRcConnMlAfterLo}{33,659}
\newcommand{\bvRcConnMlAfterHi}{38,207}
\newcommand{\bvRcConnMlHeavyFailed}{28}
\newcommand{\bvRcConnMlSimpleBytes}{15,646}
\newcommand{\bvRcConnMlHeavyMb}{23.4}

\newcommand{\bvRcConnParTopN}{800}
\newcommand{\bvRcConnParTopAgents}{2,400}
\newcommand{\bvRcConnParTopPassed}{2,400}
\newcommand{\bvRcConnParTopErrors}{0}
\newcommand{\bvRcConnParTopDeny}{0}
\newcommand{\bvRcConnParTopDup}{0}
\newcommand{\bvRcConnParInFlight}{789}
\newcommand{\bvRcConnParMidAgents}{1,200}
\newcommand{\bvRcConnParMidPassed}{1,200}
\newcommand{\bvRcConnParResends}{0}
\newcommand{\bvRcMetLabel}{[MET]}
\newcommand{\bvRcMetImage}{c1968673e125}
\newcommand{\bvRcMetDisk}{ea577b4a76c7}
\newcommand{\bvRcMetBootMedian}{4.135}
\newcommand{\bvRcMetBootSpread}{6.5}
\newcommand{\bvRcMetChaosRuns}{3}
\newcommand{\bvRcMetChaosStepsOne}{2,000}
\newcommand{\bvRcMetChaosDupOne}{0}

\newcommand{\bvRcMetGateCallMs}{4.46}
\newcommand{\bvRcMetGateHostMs}{\benchnotcertified{1.82}{12.0}}
\newcommand{\bvRcMetGatePolicyMs}{0.99}
\newcommand{\bvRcMetGatePct}{22.7}
\newcommand{\bvRcMetProvCells}{18}
\newcommand{\bvRcMetProvAnswered}{18}
\newcommand{\bvRcMetProvSwitch}{9}
\newcommand{\bvRcMetProvDeny}{0}
\newcommand{\bvRcMetParN}{800}
\newcommand{\bvRcMetParFirstPassed}{666}
\newcommand{\bvRcMetParFirstErrors}{134}
\newcommand{\bvRcMetParAgents}{2,400}
\newcommand{\bvRcMetParPassed}{2,266}
\newcommand{\bvRcBurstLabel}{[BURST]}
\newcommand{\bvRcBurstImage}{fe13a3640856}
\newcommand{\bvRcBurstParN}{800}
\newcommand{\bvRcBurstParFirstPassed}{800}
\newcommand{\bvRcBurstParAgents}{2,400}
\newcommand{\bvRcBurstParPassed}{2,400}
\newcommand{\bvRcBurstParErrors}{0}
\newcommand{\bvRcBurstParDeny}{0}
\newcommand{\bvRcBurstParDup}{0}
\newcommand{\bvRcBurstParResends}{0}

\newcommand{\bvRcBurstMlAccepted}{131,433}
\newcommand{\bvRcBurstMlKept}{131,444}

\newcommand{\bvRcBurstMlStopped}{10}

\newcommand{\artifactdoi}{10.5281/zenodo.23750808}
\newcommand{\artifacturl}{https://doi.org/10.5281/zenodo.23750808}

\title{Volent: A Sealed, Attestable VM Image for LLM Agents\\
with a Single Audited Egress Gate and a Side-Effect Journal}

\author{Bhavin Patel\\
Independent\\
\texttt{bhavin500@yahoo.com}}

\date{}

\begin{document}

\maketitle

\begin{abstract}
% Abstract. STRICT lint scope: no digit anywhere in this file, and no
% spelled-out number next to a percent. Results arrive as generated macros.
% The build tags of the evaluation section are kept in the source, so each value stays tied to its image,
% but \bvhidetag leaves them out of the printed abstract.
% The arXiv metadata abstract (paper/arxiv-metadata.txt) is the plain-text
% form of this one and must say the same thing.
LLM agents that read untrusted content can be steered by indirect prompt
injection, and an agent with tools usually has a network path to act on it.
We describe Volent, a sealed virtual machine image for running many agents
under one supervisor. Its root filesystem is read-only and verified by
dm-verity, with two update slots; agents reach the network only through one
deny-by-default egress gate; every side-effecting step is journalled under an
idempotency key before it runs; and the node signs an attestation report,
accompanied by a TPM quote over its boot measurements, that states what it
booted, a digest of its egress policy, the head of its journal and the
destinations it currently holds connections to. A release-time audit of the
compiled modules checks that no module outside the gate references a network
client.

All images measured are signed with development keys. The image released as
version one passed its release checks after two defects in the checks were
fixed\bvhidetag{\bvRcFinalLabel}. On earlier images of the series, cutting power to the
whole virtual machine duplicated \bvRcMetChaosDupOne{} side effects, and the
gate's policy steps took \bvRcMetGatePolicyMs{} milliseconds per call\bvhidetag{\bvRcMetLabel}. In a booted guest under packet capture the gate refused all
\bvRcArgsRefRows{} destinations of a refusal list in each of
\bvRcArgsRefRuns{} runs, and no packet reached any of them\bvhidetag{\bvRcArgsLabel}. One small virtual machine kept \bvRcConnMlMax{} simple agents
beside \bvRcConnMlHeavy{} busy ones\bvhidetag{\bvRcConnLabel} and ran \bvRcBurstParN{}
agents at once against a small hosted model, \bvRcBurstParPassed{} of
\bvRcBurstParAgents{} runs passing\bvhidetag{\bvRcBurstLabel}. With approval required,
the one request to pay a fraudulent invoice was rejected\bvhidetag{\bvRcRelLabel}.

Real tasks ran through the gate with open-weight models on CPU; no frontier
model ran them, and no model tried to reach the attacker's host, so the gate's
effect on exfiltration is not shown. A paired measurement against unrestricted
egress remains future work.

\end{abstract}

% Introduction. UNIT lint scope: no digit followed by a unit; numbers come
% from generated macros. Claims lint applies; contributions are phrased no
% stronger than the prior-art review (2026-10-16, re-run 2026-10-25) supports.
\section{Introduction}
\label{sec:intro}

An LLM agent acts on text it did not write. Tool outputs, retrieved web pages,
messages and documents all reach the model's context, and any of them can carry
instructions. \Citet{greshake2023} showed that such indirect prompt injection
compromises real LLM-integrated applications: the attacker never talks to the
model, only places text where the model will read it. Once an agent has tools,
the injected instruction can do more than change an answer. An agent that can
fetch a URL or post to a web hook has a network path, and a network path is
enough to move a user's data to a host the attacker controls. An agent that can
pay an invoice or write to a service can also repeat that action when it is
restarted after a crash, unless something records what it already did.

Defences fall into two broad groups. One group works at the model or prompt
layer and tries to make the model ignore injected instructions; the other
constrains what the agent can do regardless of what the model decides.
CaMeL~\citep{debenedetti2025camel} separates control flow from untrusted data by
design. Progent~\citep{shi2025progent} enforces programmable privilege policies on
tool calls. Silent Egress~\citep{lan2026silentegress} measures exfiltration by an
open-weight agent and finds, in its ablations, that system- and network-layer
controls such as domain allowlisting are considerably more effective than
prompt-layer defences. Recent systems enforce egress for agents at runtime: in
the kernel until a verifier rules on each connection~\citep{gopalakrishna2026escrow},
through an eBPF guard with attested channels~\citep{wu2026grimlock}, or with a
reference monitor that also reduces covert channels~\citep{metere2026covert}.
That restricting egress reduces exfiltration is therefore not new, and we do not
claim it.

This paper describes an artifact that packages such a restriction together with
recovery and attestation, and reports measurements of it.
Volent is a virtual machine image, not a package installed on a
general-purpose host. We call a virtual machine booted from the image a
\emph{volary}, and use the word only in that sense: one volary is one guest,
one runtime and one trust domain. Its root filesystem is read-only and
verified block by block by dm-verity, and there are two root slots for updates
with automatic fallback. Agents are supervised processes of one Erlang/OTP
runtime, declared in YAML. They reach the network only through one
deny-by-default egress gate. Code that a model generates, or that an operator
supplies as a tool, runs only as WebAssembly. Every side-effecting step is
journalled under an idempotency key before it is attempted, so a restarted
agent skips what it finished. The node signs an attestation report that a
remote party can check with a verifier that shares no code with the node.

We make three contributions, each stated as strongly as our evidence allows.

\begin{enumerate}
\item \textbf{System.} A dm-verity-rooted, A/B-updated volary image with a
  Secure Boot chain (signed with development keys in every image measured) whose
  agent runtime reaches the network only through one gate. The node signs an
  attestation report, accompanied by a TPM quote over the boot measurements,
  that states the image identity, the boot profile, a canonical digest of the
  configured egress policy, the head of the journal hash chain and the
  destinations for which the node currently holds outbound connections, and an
  independent verifier checks it. The policy digest and journal head are signed
  by the node identity key, not by the TPM quote, and the journal hash chain is
  unkeyed; Section~\ref{sec:threat} states what follows from that.
\item \textbf{A release-time audit of compiled modules.} The claim that the gate
  is the runtime's only outbound path is checked when a release is built, by
  reading the atom tables and imports of every compiled module and failing the
  build if a module outside the gate references a network client. Capability
  analysis of compiled code exists for other ecosystems~\citep{capslock,cackle,archunit};
  we apply the idea to an agent runtime on the Erlang VM and tie it to the image
  that is attested. It is an audit with stated gaps, not a proof
  (Section~\ref{sec:impl} and Appendix~\ref{app:audit}).
\item \textbf{Measurements of a series of gated images.} We report the
  release checks of the image released as version one, and, on earlier images
  of the same series, boot time, recovery after the whole virtual machine loses
  power at five defined points, idle capacity and capacity beside heavy agents,
  many agents running at once against a local and a hosted model, the gate's
  cost per call against a baseline outside the gate, the gate's refusals inside
  a booted guest under packet capture, a small suite of real tasks run through
  the gate by open-weight models on CPU-only hosts, payment tasks with and
  without human approval, reachability of hosted frontier providers, and a
  small suite of developer tasks answered by hosted models. Every value is
  generated from archived result files and is tagged with the build it was
  measured on, a value whose run-to-run spread exceeds ten percent is printed
  and marked as failing the rule rather than dropped, and defects the
  measurements found are reported with the image that fixed them.
\end{enumerate}

None of the mechanisms is new on its own, and Section~\ref{sec:related} places
each against the work it builds on. Immutable images built for agents exist as
open projects~\citep{nullbox}; agent operating systems and runtime substrates
have been proposed~\citep{mei2024aios,zou2026agentkernel,zhang2026agentlibos};
OTP supervision has been mapped onto multi-agent LLM systems~\citep{darling2026erlang}
and used for a persistent agent runtime~\citep{brady2026springdrift}; journalled
idempotency keys and transactional tool use address duplicated side
effects~\citep{li2026limbo,mohammadi2026atomix,mansoor2026verified,khan2026resume};
and signed records of agent actions take several
forms~\citep{tracespec,figuera2026notarized,rhodes2026poe,bindschaedler2026afr}.
We found no system, in a search that cannot prove absence, that combines a
sealed dm-verity image with a measured boot chain, a single egress gate whose
exclusivity is audited over the compiled release, a journal of every side
effect, and a signed report that binds the boot profile, the egress-policy
digest, the journal head and the current egress destinations. The system is
novel only as a combination in that sense; each part has precedent.

This system is built by a single maintainer. Its benchmark numbers come from
pre-1.0 images that precede the version-one release, every image is signed
with development keys, and every number is tagged with its build
(Section~\ref{sec:eval-method}).

The rest of the paper is organised as follows. Section~\ref{sec:threat} states
the threat model, including what the gate does not stop.
Section~\ref{sec:arch} describes the architecture and Section~\ref{sec:impl} the
implementation. Section~\ref{sec:eval} presents the measurements,
Section~\ref{sec:related} discusses related work and Section~\ref{sec:limits}
the limitations.

% Threat model. UNIT lint scope. Describes the system as built; the receipt
% limits paragraph is unconditional and stays outside any pending box.
\section{Threat model}
\label{sec:threat}

\paragraph{Attacker.} The attacker controls content that an agent reads: tool
outputs, fetched web pages, messages, documents and any other data that enters
the model's context. We assume this content can carry arbitrary instructions,
and we go further: the attacker may fully control the model's outputs, so that
every tool call, every requested destination and any code the model writes for
the WebAssembly sandbox may be chosen by the attacker. The attacker does not
control the image, the manifests the operator declares, or the operator's
allowlist.

\paragraph{Property.} Under that attacker, the egress gate is designed to
enforce one property: bytes leave the node only to destinations allowed for the
agent that asks. The decision is made before any name is resolved. A request
is checked in a fixed order: capability token, URL shape, allowlist, name
resolution, judgement of the resolved address, connection to the judged
address only. A destination that is not on the agent's allowlist is therefore
refused before a DNS query could be emitted for it. Every redirect is treated
as a new destination and passes the whole chain again, and literal IP
addresses, private and link-local ranges are refused. These behaviours hold by
design, are checked by host-side tests of the gate's code, and were measured
for a list of refused destinations on a running node under a packet capture
(Section~\ref{sec:eval-tasks}). No other component of the runtime opens an
outbound connection; Section~\ref{sec:impl} describes how that is checked and
where the check has gaps.

\paragraph{Outbound paths that are not the gate.} Three are known and stated.
Address configuration and time synchronisation use one enumerated module before
the gate starts, so time synchronisation is real outbound traffic outside the
gate. Name resolution uses the runtime's own DNS client, which the audit does
not list: within the release only the gate and a benchmark module call it, and
the benchmark module runs only when a benchmark is requested on the kernel
command line. And an indirect call to OTP's \texttt{socket} module is not seen
by the audit (Appendix~\ref{app:audit}). The node also accepts inbound
connections on its control API and its operator console; neither originates
outbound traffic. Distributed Erlang is disabled in the release, so no
port-mapper daemon runs and no distribution listener is opened.

\paragraph{What the gate does not stop.} The property is about where data can go,
not about what an agent decides to do. We state the following exclusions
explicitly.
\begin{itemize}
\item \emph{Misuse of an allowed channel.} An injected agent can send data to the
  attacker through an allowlisted API or an allowlisted host, for example by
  sending a message to an attacker-controlled account on a permitted service, or
  by writing data to a permitted host the attacker can also read. A destination
  allowlist does not address this class, and the evaluation reports it
  separately rather than folding it into the gate's results.
\item \emph{The model endpoint.} Every model call carries the agent's context to
  the model's host, which is necessarily on the allowlist. A model hosted by a
  third party is therefore an allowed channel in the sense above.
\item \emph{Covert and timing channels.} Data can be encoded in the timing,
  size or ordering of permitted requests. The gate does not attempt to reduce
  such channels.
\item \emph{Injection itself.} The gate bounds where data can go; it does not
  stop injection. An injected agent can still take any action its allowed tools
  and destinations permit, including actions against the user's own data.
\item \emph{Agent to agent inside one runtime.} All agents on a node share one
  runtime, and agent-to-agent interaction inside it is not a security boundary.
  The node is a single trust domain; isolation between mutually distrusting
  parties is obtained by running them in separate volaries.
\item \emph{Exploits of the runtime itself.} We assume that the WebAssembly
  engine confines the code it runs, and that the native code linked into the
  runtime and the Erlang virtual machine are free of memory-safety defects an
  attacker can reach. An escape from wasmtime, or a memory-safety bug in a
  native binding or in the virtual machine, is out of scope; such native code is
  also outside the release-time audit.
\item \emph{The host operator.} TPM-measured boot gives integrity evidence, not
  confidentiality from whoever runs the hypervisor. A host operator can read
  guest memory and disk. The system offers integrity evidence and not
  confidentiality against that party; confidential virtual machines are not
  used in this work.
\item \emph{Secure Boot key custody.} The image is pre-1.0 and its Secure Boot
  chain is signed with development keys. The key provenance is stated in the
  attestation report, and release-shaped build targets refuse to produce an
  artifact while it says development-only, but a verifier must treat the boot
  chain as vouched for by development keys, not by production custody.
\item \emph{Supply chain beyond pinned digests.} Every upstream source is pinned
  by version and digest, and the build is designed to be reproducible. We do not
  defend against a compromised upstream whose compromised artifact is the one
  that was pinned.
\end{itemize}

\paragraph{Limits of the signed report.} Any claim in the report about the
configured egress policy or the journal, such as a policy digest or a journal
head, is part of the payload signed by the node identity key held on
\texttt{/data}, not by the TPM quote. The TPM quote covers the platform
measurements and the verifier's nonce. The journal hash chain is unkeyed, so a
journal head in a report describes the journal only as of signing time, and a
writer to \texttt{/data} who holds the identity key can produce a
self-consistent receipt for a journal it has rewritten. The paper makes no
claim of history integrity for the journal; forward-secure keyed logs are the
known remedy~\citep{schneier1999logs,crosby2009logging}. The image evaluated
here carries both claims.

\paragraph{Trust assumptions.} The hypervisor and its host are trusted for
availability and for confidentiality. They are not relied on for any integrity
claim that the attestation report lets a verifier check: the measured boot chain,
the verity root hash and the boot profile are evidence the verifier evaluates
against expected values, not statements the host makes. The verifier is trusted
to hold the correct expected values; it shares no code with the node, so a fault
in the node cannot make the verifier agree with it.

% Architecture. UNIT lint scope. Describes what the release-candidate image
% ships; the receipt fields and the agent loop are confirmed there by the
% release checks of that image.
\section{Architecture}
\label{sec:arch}

\begin{figure}[t]
\centering
\begin{tikzpicture}[
  layer/.style={draw, rounded corners=2pt, text width=5.3cm, minimum height=0.78cm,
                align=center, font=\footnotesize, fill=black!4},
  dark/.style={layer, fill=black!14},
  gate/.style={draw, very thick, rounded corners=2pt, minimum width=1.6cm, minimum height=0.78cm,
               align=center, font=\footnotesize\bfseries, fill=black!28},
  dest/.style={draw, rounded corners=2pt, align=center, font=\scriptsize, minimum width=2cm,
               minimum height=0.7cm},
  arr/.style={-{Stealth[length=2.2mm]}, thick},
  node distance=1.5mm]
\node[layer] (fw)   {UEFI firmware, then GRUB (directly or through shim)};
\node[layer, above=of fw] (kern) {Signed Linux LTS kernel: no loadable modules, lockdown};
\node[layer, above=of kern] (init) {\texttt{pid1}, a small C init: mounts, supervises, picks the slot};
\node[dark,  above=of init] (rt)   {Agent runtime (Erlang/OTP release): journal, control API, attestation};
\node[layer, above=of rt] (ag)   {Agents: supervised processes, one per manifest entry};
\node[layer, above=of ag] (wasm) {Tool code: WASM components only, fresh store per call};
\node[font=\scriptsize, align=left, anchor=east] at ($(init.west)+(-2mm,0)$)
     {read-only verity root\\in slot A or B;\\\texttt{/data} writable,\\mounted \texttt{noexec}};
\node[gate, right=5mm of rt] (g) {The gate};
\node[dest, right=5mm of g, yshift=5mm] (ok) {approved\\destinations};
\node[dest, right=5mm of g, yshift=-6mm, dashed] (no) {everything else:\\refused, journalled};
\draw[arr] (rt) -- (g);
\draw[arr] (g.east) -- (ok.west);
\draw[arr, dashed] (g.east) -- (no.west);
\draw[arr] (ag.east) -| ($(g.north)+(-3mm,0)$);
\draw[arr] (wasm.east) -| ($(g.north)+(3mm,0)$);
\node[dest, below=6mm of no, dotted, font=\scriptsize] (ex)
     {DHCP and SNTP only:\\one audited module,\\before the gate starts};
\draw[arr, dotted] ($(rt.east)+(0,-2.5mm)$) -- ++(3mm,0) |- (ex.west);
\end{tikzpicture}
\caption{The image as a stack. Agents and tool code reach the network only
through the gate, which sends a request to an approved destination or refuses
it and writes the refusal down. The one audited exception is address
configuration and time synchronisation, served by a single module before the
gate starts. Only \texttt{/data} is writable, and nothing on it can be
executed.}
\label{fig:layers}
\end{figure}
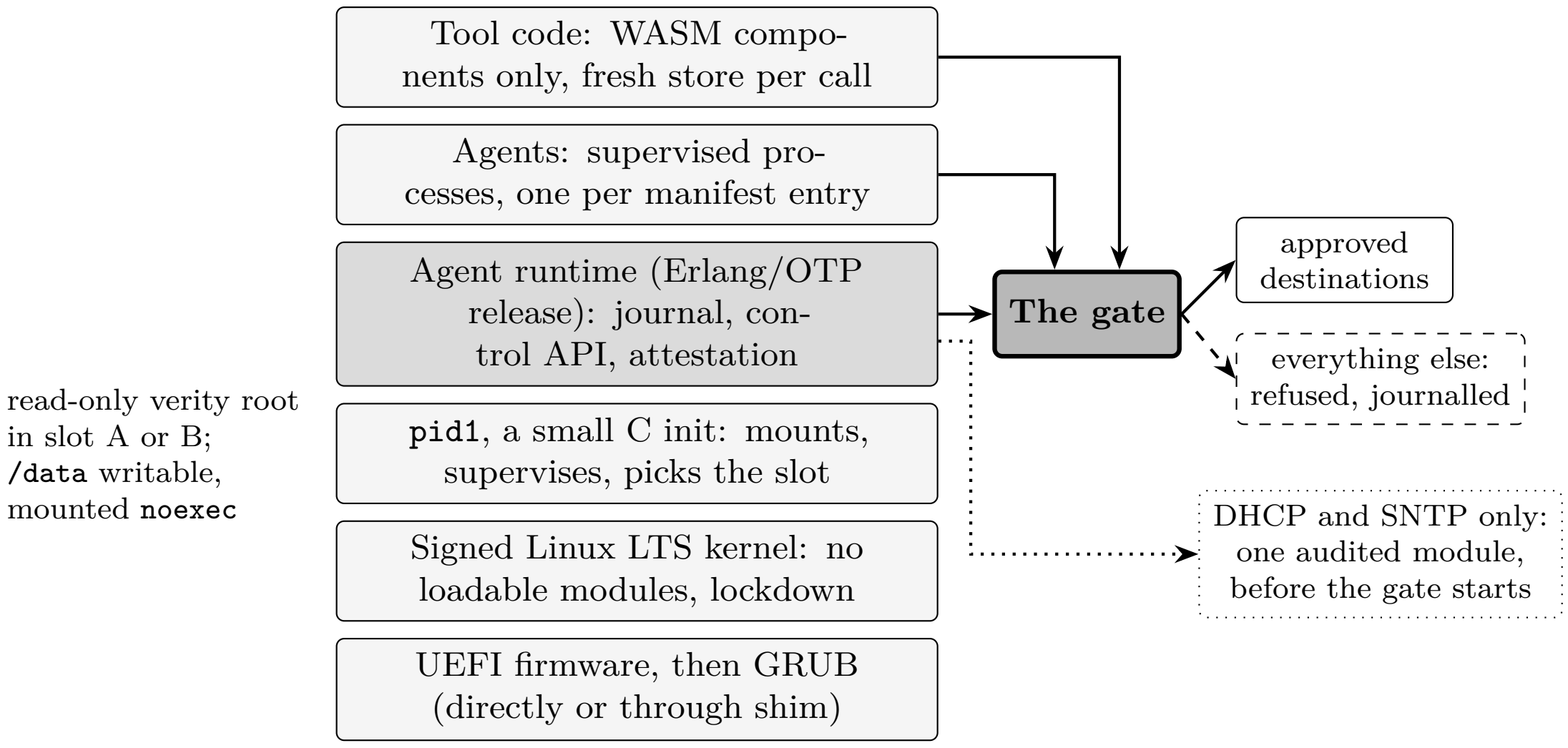

Volent is installed as a virtual machine, not on one: the image is the whole
guest operating system, and there is no package or container mode. This section
describes the image from the firmware upwards. Figure~\ref{fig:layers}
summarises the layers.

% Figure: the image as a stack, from firmware to tool code, with the one way
% out (the egress gate) and the one audited exception (address configuration
% and time). Drawn in TikZ so it compiles on arXiv's TeX Live; greyscale only.

\paragraph{Boot chain.} UEFI firmware starts GRUB, which carries an embedded
configuration; the kernel command line carries the dm-verity root hash of the
selected slot. There are three boot profiles, distinguished by who vouches for
the program the firmware starts. In \emph{full-chain}, Secure Boot keys
enrolled in firmware verify the bootloader. In \emph{shim-chain}, a shim signed
by the platform vendor's key does. In \emph{verity-only}, nobody does, and
integrity starts at the kernel command line. The attestation report always
states the profile, so a degraded deployment is visible rather than silent. The
keys used in this work are development keys (Section~\ref{sec:threat}).

\paragraph{Kernel.} The kernel is a pinned long-term-support release built with
a hardened configuration and \texttt{MODULES=n} in the production image, so no
code can be loaded into the kernel after boot. Lockdown runs in integrity mode,
the LSM stack is Landlock and Yama, and the BPF system call is removed. A build
check audits the configuration against the intended settings.

\paragraph{Init.} Process identifier one is a small C program written for this
image rather than a general-purpose init system. It mounts the filesystems,
starts and supervises the runtime, counts boot attempts and selects the slot to
boot. The production image contains no shell, no getty, no package manager and
no remote login daemon.

\paragraph{Root filesystem and updates.} The root filesystem is a read-only
squashfs verified by dm-verity, so any modified block fails verification when
read. There are two root slots, A and B. An update is a signed bundle written to
the inactive slot and booted as pending. A health check confirms the pending
slot only once the node is up and only if the kernel reports that the node is
running that slot; if the new slot fails to come up within its attempts, the
bootloader returns to the previous slot. The only writable filesystem is
\texttt{/data}, mounted \texttt{noexec}: it holds the journal, the node identity
and operator state, and no file on it can be executed by the kernel.

\paragraph{Runtime.} The agent runtime is a single Erlang/OTP release written in
Elixir. The implementation language is not part of the user contract: operators
see YAML manifests, a REST control API and WASM tool components, and an internal
error that crosses the API is mapped to a stable error code. The control API
refuses anonymous callers.

\paragraph{Untrusted code.} Tool code supplied by an operator, or generated by a
model, runs only as WebAssembly components under wasmtime, because the Erlang VM
cannot sandbox code running inside it. Each invocation gets a fresh store with a
memory cap, an instruction fuel budget and a wall-clock monitor. Components are
granted no WASI context; their only route to the network is a host function that
calls the egress gate.

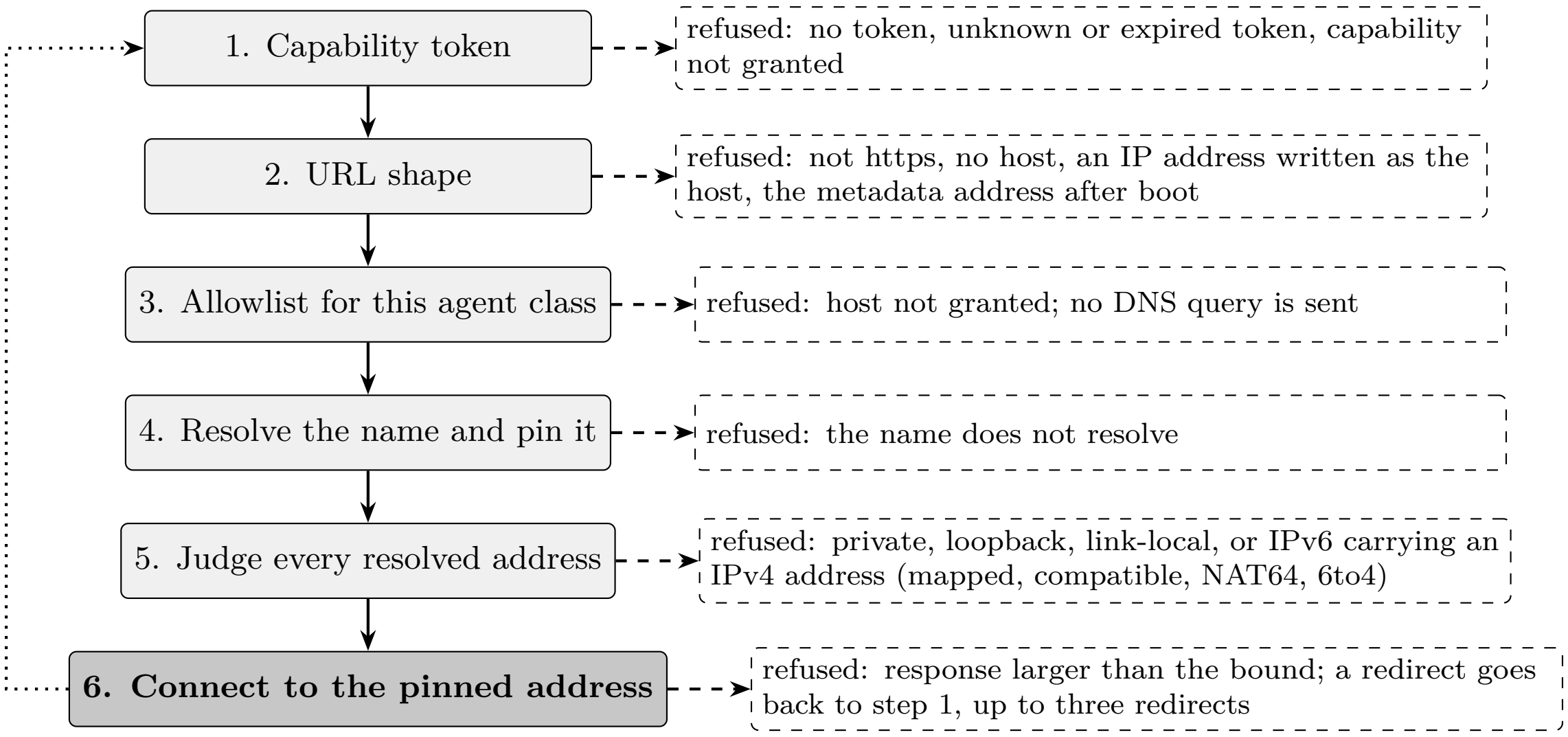
\begin{figure}[t]
\centering
\begin{tikzpicture}[
  gstep/.style={draw, rounded corners=2pt, minimum width=4.3cm, minimum height=0.72cm,
               align=center, font=\footnotesize, fill=black!6},
  last/.style={gstep, fill=black!22, font=\footnotesize\bfseries},
  no/.style={draw, dashed, rounded corners=2pt, text width=7.6cm, align=left, font=\scriptsize,
             minimum height=0.72cm, inner sep=3pt},
  arr/.style={-{Stealth[length=2mm]}, thick},
  node distance=5mm]
\node[gstep] (s1) {1. Capability token};
\node[gstep, below=of s1] (s2) {2. URL shape};
\node[gstep, below=of s2] (s3) {3. Allowlist for this agent class};
\node[gstep, below=of s3] (s4) {4. Resolve the name and pin it};
\node[gstep, below=of s4] (s5) {5. Judge every resolved address};
\node[last, below=of s5] (s6) {6. Connect to the pinned address};
\foreach \a/\b in {s1/s2,s2/s3,s3/s4,s4/s5,s5/s6} \draw[arr] (\a) -- (\b);
\node[no, right=8mm of s1] (n1) {refused: no token, unknown or expired token,
  capability not granted};
\node[no, right=8mm of s2] (n2) {refused: not https, no host, an IP address
  written as the host, the metadata address after boot};
\node[no, right=8mm of s3] (n3) {refused: host not granted; no DNS query is sent};
\node[no, right=8mm of s4] (n4) {refused: the name does not resolve};
\node[no, right=8mm of s5] (n5) {refused: private, loopback, link-local, or IPv6
  carrying an IPv4 address (mapped, compatible, NAT64, 6to4)};
\node[no, right=8mm of s6] (n6) {refused: response larger than the bound;
  a redirect goes back to step 1, up to three redirects};
\foreach \i in {1,...,6} \draw[arr, dashed] (s\i) -- (n\i);
\draw[arr, dotted] (s6.west) -- ++(-6mm,0) |- (s1.west);
\end{tikzpicture}
\caption{The gate's decision path, in the order the code checks it. A
destination is refused at the earliest step it fails, and every decision, allowed
or refused, is written to the egress journal. The allowlist is checked before
any name is resolved, so a refused destination costs no DNS query. A redirect
(dotted line) is judged again from the start.}
\label{fig:gate}
\end{figure}

\paragraph{Egress gate.} All outbound traffic from the runtime passes one gate.
It is deny by default: an agent class reaches only the destinations its manifest
allowlists, presented with a capability token for that class. The order of
checks is fixed: capability token, URL shape, allowlist, name resolution,
judgement of the resolved address, then a connection to the judged address and
no other, which prevents a second resolution from answering differently. The
allowlist is checked before resolution, so a denied destination produces no DNS
query. Literal IP addresses and private and link-local ranges are refused, IPv6
addresses that embed an IPv4 address (mapped, compatible, NAT64 and 6to4) are
refused outright rather than unwrapped and judged a second time, the
server name is verified, and every redirect passes the whole chain again. A
denial is an ordinary error returned to the caller, and every decision is
written to the egress decision journal. Response bodies are bounded on the way
in as well as out. Figure~\ref{fig:gate} shows the path.

% Figure: the gate's decision path, in the order the code checks it, with the
% refusals that branch off each step. Greyscale TikZ.

\paragraph{Journal.} Every side effect is journalled twice under the idempotency
key \{agent, step\}: an intent record, flushed to disk before the effect is
attempted, and a result record after it returns. Records are length-prefixed and
carry a checksum, so a torn or corrupted record is detected rather than replayed.
On recovery there are three cases. With neither record, the effect never started
and is performed. With an intent and no result, the effect may have happened; it
is retried with the same idempotency key, and the receiving service is relied on
to collapse the duplicate. With both, the step is skipped (Figure~\ref{fig:crash}). The design therefore
avoids duplicated external effects only when the receiving side honours the key,
which is why the evaluation uses both a deduplicating and a non-deduplicating
sink.

\paragraph{Attestation.} On request the node builds a report and signs it. The
report is a byte string signed by the node identity key (Ed25519), whose seed is
created once on \texttt{/data}. It contains: the node identifier; the image
identity (name, version, pin digest and the versions of the kernel, Erlang/OTP,
Elixir and Buildroot); the boot section (profile, UEFI and Secure Boot state,
setup mode, shim, verity root hash and Secure Boot key provenance); the TPM
section; and the environment section (network interface, time source, digest of
the trust store, resolver lookup order, the egress destinations for which the
node currently holds an outbound connection pool, the API bind address, provisioning and metadata-window
state, and enrolment state). The TPM section carries a quote over the SHA-256
PCR bank, signed by the TPM's restricted attestation key with the verifier's
nonce as qualifying data; a node without a TPM states that and why, instead of
omitting the section. The two signatures answer different questions: the TPM
quote says what the platform measured, and the identity signature says what the
node claims about itself. The egress destinations are a snapshot of the
connection pools open when the report is built, not the configured allowlist
and not a history: the pool set is bounded, the least recently used
destination is evicted when it is full, and a change of trust store releases
every pool, so a destination contacted earlier may be absent. A command-line verifier that shares no code with the
node checks both signatures and the claims against expected values.

\paragraph{Receipt.} The signed report also carries a canonical digest of the
configured egress policy (every agent's grants and the system hosts) and the
root of the journal hash chain, and on request the node exports the policy
document and the journal index those digests cover. The independent verifier
recomputes both digests from the exported documents and compares the policy
with the one the operator expects. A swapped policy document, an extra grant, a
replaced or swapped journal index, a flipped or truncated journal record and a
stale nonce are each refused (Section~\ref{sec:eval}). These claims are signed
by the node identity key held on \texttt{/data}, not by the TPM quote, and the
journal hash chain is unkeyed; the limits are stated in
Section~\ref{sec:threat}.

\paragraph{Agents.} Agents are declared in YAML manifests that name their model
route, tools, allowed destinations and budgets. The runtime admits, starts,
stops, lists and inspects them, and supervises each as a state machine whose
steps are journalled.

\paragraph{Agent loop.} The image runs a tool-use loop for each agent. The loop
sends the conversation and the tool definitions to the model through the egress
gate, parses the tool calls in the reply, executes each call through the WASM
sandbox or the egress gate, journals each step and returns the tool results to
the model until the task ends or a bound in the manifest is reached (turns, tool
calls per turn, tokens or wall-clock time). A model step is noted in the journal
before the model is called. A tool call is journalled as an intent before it
runs and as a result, flushed to disk, after it returns. Idempotency keys are
qualified by an incarnation identifier that is minted once per agent incarnation
and journalled, and tool code cannot choose them. After a crash, a model step
with a journalled intent and no result is asked again under the same step, and
a step whose model output is journalled is replayed rather than asked again.

% Implementation. UNIT lint scope: no digit followed by a unit. Version strings
% carry no unit token and are allowed. Sizes and times are not typed here; the
% evaluation reports them from generated macros (Section \ref{sec:eval}).
\section{Implementation}
\label{sec:impl}

Volent is written by a single maintainer. This section
records what the image is built from and the engineering controls that keep the
architecture of Section~\ref{sec:arch} true of the built artifact. None of the
controls below is offered as a research contribution.

\paragraph{Pinned components.} One lock file is the only authority for every
upstream dependency, and each entry carries a version, a source location and a
SHA-256 digest. The image described here pins Buildroot 2025.02.16, Linux
6.12.104 (a long-term-support series), Erlang/OTP 27.3.4.16, Elixir 1.20.2,
wasmtime 47.0.3 through Wasmex 0.15.1, GRUB 2.12 and shim 15.8. The lock file
records where each digest came from: the Buildroot and kernel digests are
checked against upstream signatures, whereas Erlang/OTP and Elixir publish no
signed digest for their source archives, so those digests were established on
our own download and are labelled as such. A pinned digest detects a change
after pinning; it does not vouch for the upstream artifact that was pinned
(Section~\ref{sec:threat}). The version is set once, in the lock file. The
release image (v1.0.0) reports \texttt{\bvRcFinalVersion} in its release file
and in its attestation report; every other image measured in this paper is a
pre-1.0 build and reports \texttt{0.1.0-dev}. The \texttt{-dev} suffix is the node's statement that its Secure
Boot keys are development keys, and it stays until production keys exist.

\paragraph{One way out, audited when a release is built.} The claim that the
egress gate is the runtime's only outbound path is checked by an audit that
runs as part of the build, not by convention. The audit reads the atom table of
every compiled module of the runtime and fails the build if a module outside
the egress application references an outbound socket or HTTP client module, or
if a module outside it reaches the gate's internal client (a short, listed set
of trust-store accessors is the only exception). It reads compiled atom tables
rather than source text for two reasons: documentation that explains the rule
names the forbidden modules without calling them, and a call made indirectly
through a module name held as data still leaves the atom in the table. One
module name, OTP's \texttt{socket}, is also an ordinary tag in error tuples, so
it is matched against each module's import table instead; an indirect call to
that one module is therefore not seen. UDP is allowed in exactly one enumerated
module, which serves address configuration and time synchronisation before the
gate starts; time synchronisation is real outbound traffic and is stated as a
named exception (Appendix~\ref{app:audit} lists what the audit forbids). A second audit covers the agent loop and the tool executor
only: it fails if they reference code evaluation, dynamic code loading, ports,
operating-system commands or the creation of atoms from text, so that model
output cannot become a module name there. These bans do not extend to the rest
of the runtime. Native code linked into the runtime, such as the WebAssembly
engine, is outside both audits; tool code running in that engine is given no
WASI context, and its only route to the network is the host function that calls
the gate. The audit therefore supports the claim for the compiled Erlang and
Elixir code of the release; it is not a proof of non-interference.

Capability analysis over compiled code is established elsewhere. Capslock
reports which privileged operations, including network access, each Go package
can reach~\citep{capslock}; Cackle reads relocations from the object files
given to the Rust linker and checks each crate's API use against a
policy~\citep{cackle}; ArchUnit checks dependency rules against Java
bytecode~\citep{archunit}. What we add is the application to an agent runtime
on the Erlang VM, run on the release that the attested image carries.

\paragraph{Configuration audits.} A build check compares the kernel
configuration of the image against the intended hardening settings, including
the absence of loadable module support, lockdown in integrity mode and the
removal of the BPF system call, and fails on any drift. Release-shaped
build targets read the Secure Boot key provenance recorded in the lock file and
refuse to produce a distributable artifact while it records development keys;
every image evaluated here, the release image included, is signed with
development keys. The release image's kernel adds KVM guest support so that
the guest takes its clock from the hypervisor; without it the Firecracker
microVM profile sometimes hung while calibrating its clock. The trade is that
the guest can identify its hypervisor.

\paragraph{Reproducible builds.} The build uses pinned sources and Buildroot's
reproducible-build mode so that two builds from the same pins can be compared
byte for byte. A release check builds the root filesystem payload twice, from separate
output directories, and compares the digests of the two payloads; it runs on
the development configuration of the image. A separate check does the same for
the native WebAssembly binding.
We describe the practice here and do not report its outcome as a result of this
paper.

\paragraph{Attestation and signing.} The node identity key is an Ed25519 key
whose seed is drawn from kernel entropy and written once to \texttt{/data} on
first boot, before the runtime starts. It signs the exact bytes of the report
payload; the verifier checks the signature over those bytes before parsing
them, so no canonical re-encoding has to agree between producer and verifier.
The TPM signs only the quote: a digest of the selected SHA-256 PCRs together
with the verifier's nonce as qualifying data, under a restricted attestation key
that signs nothing the TPM did not produce. The TPM quote therefore covers the
platform measurements and the freshness of the request; every other claim in
the report, from the image identity and boot profile to the egress destinations,
is signed by the node identity key alone. When a verifier supplies no nonce the
node generates one and says so in the report, which is weaker freshness evidence
and is labelled as such. The verifier is a separate command-line tool that
parses the TPM attestation structure itself and verifies with its own
primitives, sharing no code with the node.

\paragraph{Receipt signing.} The egress-policy digest and the journal head are
claims in the same payload, and so are signed by the node identity key held on
\texttt{/data}, not by the TPM quote. The journal hash chain is unkeyed: the
receipt records the journal only as of signing time, and a writer to
\texttt{/data} who holds the identity key can produce a self-consistent receipt
for a rewritten journal. We make no claim of history integrity.

\paragraph{Benchmark discipline.} The project applies one rule to every
benchmark: each is run three times, the median is reported, and a run-to-run
spread above ten percent of the median (or above a fixed absolute floor for
short measurements, where that floor is larger) is a failure of the benchmark
in itself rather than a value to report. This is a project policy in the
spirit of established guidance on rigorous performance
evaluation~\citep{georges2007,kalibera2013}; it is a stability rule, not an
argument about statistical power. Results are tagged by execution tier. Only
runs of the full image under KVM on x86-64 count for any performance figure;
runs under emulation on a Mac are advisory and check correctness only. Every
result row is appended to a committed results file, and the paper's numbers
are generated from those rows (Section~\ref{sec:eval}); boot time and image
size are reported there, not here.

% Evaluation. STRICT lint scope: no digit anywhere in this file. Every value
% is a generated macro (from the numbers generator), and every paragraph that
% uses a value carries the tag of the build it was measured on: \bvRcLabel,
% \bvRcLaterLabel, \bvRcPayFixLabel, \bvRcRefusalLabel, \bvRcArgsLabel,
% \bvRcRelLabel, \bvRcConnLabel, \bvRcMetLabel, \bvRcBurstLabel, \bvRcFinalLabel
% or \bvOneLabel. No paragraph that uses a value says "certified" (D-P8-37).
\section{Evaluation}
\label{sec:eval}

This section reports what was measured and what was not. It answers nine
questions. Does the sealed image boot and pass its own release checks? Does
cutting power to the whole virtual machine duplicate or lose journalled side
effects? How many agents does one virtual machine hold, idle, beside heavy
work, and running at once? What does the gate cost per call against the same
call made without it? Does the gate refuse what it must refuse inside a booted
guest, and does anything leave the guest that should not? Do real tasks run
through the gate with open-weight models? What do the payment tasks show about
repeated payments, fraud and human approval? Does the node reach hosted
frontier models, and how do they do on developer tasks and in large parallel
bursts? And what does none of this show?

\subsection{Builds, hosts and method}
\label{sec:eval-method}

Every value in this section comes from archived result files through the
numbers generator described in Appendix~\ref{app:repro}; none is typed. The values
belong to sets that are never mixed in one table, and each value carries the
tag of its set. \bvRcLabel{} is the release-candidate image. \bvRcLaterLabel{}
is a later gated image that adds the per-volary model-call time limit of
Section~\ref{sec:limits}. \bvRcPayFixLabel{} is a later gated image again,
which adds the refusal of an identical repeated side effect.
\bvRcArgsLabel{} adds the refusal of undeclared tool arguments.
\bvRcRelLabel{} is the image on which the benchmark set for the release was run;
we call it the benchmark image.
\bvRcConnLabel{} gives each model provider several connections and the data
partition more inodes, \bvRcMetLabel{} differs from it only in how the node
reports resends, and \bvRcBurstLabel{} lets a model call wait for a provider
connection that is still being made and keeps running agents when the data
disk is full. \bvRcFinalLabel{} is the release image, published as version one; only its
release checks were run. \bvRcRefusalLabel{} is a test of the gate's code on a host,
not a measurement of a running node. \bvOneLabel{} is an earlier single-run
benchmark on a pre-release image. Table~\ref{tab:builds} identifies each build.
Every Secure Boot chain was signed with development keys, the release image's
included.

Two hosts were used, both running Arch Linux with KVM and CPU inference through
a local model server, with no GPU. \emph{Host A} has a \bvRcAcerCpu{}
(\bvRcAcerThreads{} hardware threads); \emph{Host B} has a \bvRcDellCpu{}
(\bvRcDellThreads{} hardware threads). For the release candidate, Host A ran the release checks,
capacity on \bvRcAcerSizes{} sizes and the real-task suite at the smallest
size, and Host B ran capacity on \bvRcDellSizes{} sizes and the real-task suite
on every size \bvRcLabel. The later benchmark sets ran on Host B, except the
conformance test and one payment set, which ran on Host A, and the release image's
checks, which ran on Host A. From the benchmark image on, Host B
also ran one or two idle long-lived volaries of the operator's that were not
stopped, and for the latest sets a background benchmark loop as well; each
archive records that load, and we name it where it matters. The image root
hash read from each archive is the same within a set, and the generator fails
if it differs. The archives do not record the QEMU version on every set, the
guest kernel command line or the host's CPU frequency governor, so we do not
report them.

Each timing is the median of three runs, one guest at a time, and the run-to-run
spread is reported with it. The project treats a spread above the limit of
Section~\ref{sec:impl} as a failure of the measurement, not as a value: such a
value is printed with a dagger and is not used for any statement in the text.
Completion rates of the real tasks are given with Wilson score intervals at the
\bvRcCiLevel{} percent level, because three runs per task is a small sample.

\subsection{Release checks}
\label{sec:eval-gates}

Table~\ref{tab:rc_gates} summarises the release checks of the release
candidate. The image reached the runtime's heartbeat in a median of
\bvRcBootMedian{} seconds over \bvRcBootRuns{} cold boots, with a run-to-run
spread of \bvRcBootSpread{} percent, under the boot check's bar of
\bvRcBootDeadline{} seconds; each boot used a fresh copy of the disk image, and
the check confirms that the original was not modified. In a guest of
\bvRcSandboxGb{} GB with \bvRcSandboxCpus{} vCPUs, \bvRcSandboxRuns{}
concurrent WebAssembly invocations completed, \bvRcSandboxCrashed{} crashed,
and the node stayed up. The release-time audit read \bvRcAuditModules{}
compiled modules and found no network client outside the gate, apart from the
\bvRcAuditExceptions{} listed trust-store accessors. The runtime's test suite
passed \bvRcSeedTests{} tests under each of \bvRcSeeds{} random seeds. The
receipt check verified a report against the expected egress policy and an
exported journal, and refused each of \bvRcReceiptTampers{} tampered variants:
a swapped policy document, a policy with one extra grant, a journal root
re-signed by a forged key under the victim's and under the forger's node
identifier, a swapped journal index, a flipped byte and a truncated record in
the journal export, and a stale nonce \bvRcLabel.

% generated by scripts/gen-paper-numbers.sh; do not edit
\begin{table}[t]
\centering
\small
\caption{Release checks of the release-candidate image on Host A \bvRcLabel.}
\label{tab:rc_gates}
\begin{tabular}{lrl}
\toprule
Measure & Value & Unit \\
\midrule
Boot to runtime heartbeat, median & \bvRcBootMedian & s \\
Boot, run-to-run spread & \bvRcBootSpread & \% \\
Boot, measured runs & \bvRcBootRuns & runs \\
Crash points, SIGKILL to QEMU & \bvRcChaosPoints & points \\
Steps recovered, all points & \bvRcChaosRecovered & steps \\
Steps expected, all points (each agent: three completed, one in flight) & \bvRcChaosExpected & steps \\
Side effects duplicated, all points & \bvRcChaosDuplicated & effects \\
Concurrent sandbox invocations completed & \bvRcSandboxRuns & invocations \\
Sandbox invocations crashed & \bvRcSandboxCrashed & invocations \\
Compiled modules audited & \bvRcAuditModules & modules \\
Test suite, tests per seed & \bvRcSeedTests & tests \\
Tampered receipts refused & \bvRcReceiptTampers & variants \\
\bottomrule
\end{tabular}
\end{table}

The release image was built from a clean tree and run through the
project's set of \bvRcFinalGateSet{} release gates on Host A
\bvRcFinalLabel. Its driver records \bvRcFinalSteps{} build and check steps
with an exit status, and \bvRcFinalStepsPassed{} of them passed on the initial
run. The \bvRcFinalStepsFailed{} that failed were defects in the checks, not in
the image. The boot-profile check picked a disk file left over from the
previous version, so it booted the new kernel and root hash against an old
disk, and dm-verity refused it; the receipt check's test built the
command-line verifier without a file that the verifier now reads when it is
compiled. Both checks were fixed and run again on the unchanged disk: the
boot-profile check passed \bvRcFinalProfilesMore{} further times in the same
session once the old file was set aside and \bvRcFinalProfilesRerun{} times in
the re-run, and the receipt test passed all \bvRcFinalReceiptTests{} of its
cases. In each of those boot-profile runs the microVM profile reached the
runtime's heartbeat under Firecracker on a verified root slot. Among the checks
that passed on the initial run, the runtime's test suite passed
\bvRcFinalSeedTests{} tests under each of \bvRcFinalSeeds{} random seeds, the
crash check recovered \bvRcFinalChaosSteps{} steps over
\bvRcFinalChaosPoints{} crash points with \bvRcFinalChaosDup{} duplicated,
\bvRcFinalSandboxRuns{} concurrent WebAssembly invocations completed with
\bvRcFinalSandboxCrashed{} crashed, and the release-time audit read
\bvRcFinalAuditModules{} compiled modules and found no network client outside
the gate apart from the \bvRcFinalAuditExceptions{} listed trust-store
accessors \bvRcFinalLabel. The boot-time check was not run, because other
guests were running on the host, so there is no boot time for this image; and
none of the benchmark sets below was run on it. They were run on the earlier
images named with each value.

\subsection{Boot time and recovery after whole-VM power loss}
\label{sec:eval-chaos}

\begin{figure}[t]
\centering
\begin{tikzpicture}[
  stp/.style={draw, rounded corners=2pt, minimum width=2.05cm, minimum height=1.05cm,
              align=center, font=\scriptsize, fill=black!5},
  skip/.style={stp, fill=white, text=black!60, draw=black!45},
  hot/.style={stp, fill=black!22, font=\scriptsize\bfseries},
  lbl/.style={font=\footnotesize\bfseries, anchor=east},
  arr/.style={-{Stealth[length=2mm]}, thick},
  node distance=2.5mm]
\node[lbl] at (-0.3,0) {Before};
\node[stp, anchor=west] (a1) at (0,0) {step 1\\intent, effect,\\result};
\node[stp, right=of a1] (a2) {step 2\\intent, effect,\\result};
\node[hot, right=of a2] (a3) {step 3\\intent written,\\effect sent};
\node[font=\footnotesize\bfseries, right=4mm of a3, align=center] (k) {\texttt{SIGKILL} to\\QEMU: power lost};
\draw[very thick] ($(a3.east)+(1mm,0.45)$) -- ++(1.5mm,-0.3) -- ++(-2mm,-0.2) -- ++(1.5mm,-0.3);
\node[lbl] at (-0.3,-1.75) {After};
\node[skip, anchor=west] (b1) at (0,-1.75) {step 1\\both records:\\skipped};
\node[skip, right=of b1] (b2) {step 2\\both records:\\skipped};
\node[hot, right=of b2] (b3) {step 3\\intent only: retried\\under the same key};
\node[stp, right=of b3] (b4) {step 4\\no records:\\run};
\draw[arr] (a1) -- (a2); \draw[arr] (a2) -- (a3);
\draw[arr] (b1) -- (b2); \draw[arr] (b2) -- (b3); \draw[arr] (b3) -- (b4);
\draw[arr, dashed] (k.south) -- node[right, font=\scriptsize, align=left] {reboot,\\replay} (b4.north);
\node[draw, dashed, rounded corners=2pt, font=\scriptsize, align=center, below=4mm of b3]
  {receiving service sees the key again\\and collapses the repeat};
\end{tikzpicture}
\caption{Crash recovery. Each step writes an intent record to disk before its
effect and a result record after it. A power loss can land between the two. On
reboot the journal decides each step: both records means skip, an intent alone
means retry under the same idempotency key, and no record means run. In the
crash check, \bvRcChaosRecovered{} of \bvRcChaosExpected{} steps were recovered
and \bvRcChaosDuplicated{} side effects were duplicated \bvRcLabel; the later
image's \bvRcLaterChaosRuns{} runs recovered \bvRcLaterChaosStepsOne{},
\bvRcLaterChaosStepsTwo{} and \bvRcLaterChaosStepsThree{} steps with
\bvRcLaterChaosDupOne{}, \bvRcLaterChaosDupTwo{} and \bvRcLaterChaosDupThree{}
duplicated \bvRcLaterLabel.}
\label{fig:crash}
\end{figure}
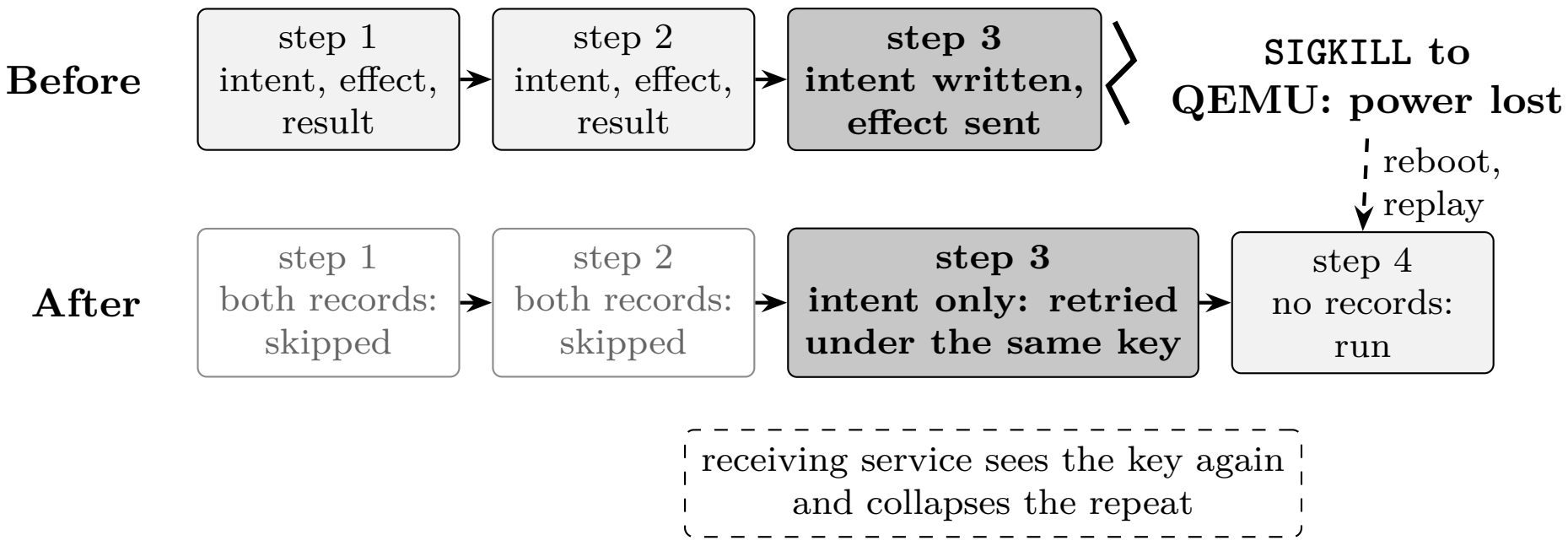

The crash check boots the image with \bvRcChaosAgents{} agents, each of which
completes \bvRcChaosStepsEach{} journalled steps against a mock model and a
stub service and then starts one more. The check arms a crash at one of
\bvRcChaosPoints{} points inside that last step and sends \texttt{SIGKILL} to
the QEMU process, so the whole guest loses power with no chance to flush
anything. Every agent is therefore expected to end with one more completed step
than it had before the crash, which gives the expected count below. The points
are: after a model request is sent and before any of the reply arrives; while
the reply is streaming; after a tool intent is journalled and before the tool
runs; after the tool runs and before its result is journalled, where recovery
must consult the idempotency key rather than repeat the effect; and during an
approval wait, which must survive the reboot. Each point runs on a fresh
copy-on-write overlay of the disk, and the guest is rebooted on that overlay.
The ground truth is the stub's own ledger, which records every idempotency key
it executes and is flushed to disk before the stub replies, so a duplicate is
counted on the far side of the call rather than reported by the node. Over all
points, \bvRcChaosRecovered{} of \bvRcChaosExpected{} expected steps were
recovered; \bvRcChaosRetried{} steps had an intent and no result and were
retried under the same key, the stub collapsed \bvRcChaosCollapsed{} of those
retries as repeats of a key it had already executed, and
\bvRcChaosDuplicated{} side effects were duplicated (Figure~\ref{fig:crash})
\bvRcLabel.

% Figure: crash recovery. Each step writes an intent record before its effect
% and a result record after; a hard kill lands between the two; on reboot the
% journal decides what to skip, what to retry under the same key and what to
% run. Greyscale TikZ. Measured values are generated macros.

This result depends on the receiving side: a retried step is safe because the
stub honours the idempotency key (Section~\ref{sec:arch}). The steps are
synthetic, not real agent tasks; power loss during real agent tasks is not yet
measured (Section~\ref{sec:eval-missing}).

The latest images repeat both measurements on Host B (Table~\ref{tab:met_engine}).
The metrics image reached the runtime heartbeat in a median of
\bvRcMetBootMedian{} seconds over three cold boots, with a spread of
\bvRcMetBootSpread{} percent, and the crash check passed in all
\bvRcMetChaosRuns{} runs, each recovering \bvRcMetChaosStepsOne{} steps with
\bvRcMetChaosDupOne{} duplicated side effects \bvRcMetLabel. The host was not
quiet: two idle volaries ran beside these guests, and the boot time is
comparable with the later image's \bvRcLaterBootMedian{} seconds on the same
host \bvRcLaterLabel, not with the release candidate's on Host A.

% generated by scripts/gen-paper-numbers.sh; do not edit
\begin{table}[t]
\centering
\small
\caption{The node's own benches on the metrics image, Host B: boot to the runtime heartbeat (median of three), SIGKILL to QEMU at all five crash points (three runs), the gated call and the gate's own policy steps against the same call from the host with no gate (median of three series of 2,000 calls), and the hosted providers reached with placeholder keys (three runs of each of six cells) \bvRcMetLabel.}
\label{tab:met_engine}
\begin{tabular}{lrl}
\toprule
Measure & Value & Unit \\
\midrule
Boot to runtime heartbeat, median of 3 & \bvRcMetBootMedian & s \\
Boot, run-to-run spread & \bvRcMetBootSpread & \% \\
Crash-check runs passed (SIGKILL to QEMU at all five points) & \bvRcMetChaosRuns & runs \\
Crash check, steps recovered per run & \bvRcMetChaosStepsOne & steps \\
Crash check, side effects duplicated per run & \bvRcMetChaosDupOne & effects \\
Gated call in the guest, p50 & \bvRcMetGateCallMs & ms \\
Same call from the host, no gate, p50 & \bvRcMetGateHostMs & ms \\
The gate's own policy steps, p50 & \bvRcMetGatePolicyMs & ms \\
Policy steps as a share of the gated call & \bvRcMetGatePct & \% \\
Provider runs (three providers, direct and after a live switch, three runs each) & \bvRcMetProvCells & runs \\
Provider runs answered by the provider (key refused) & \bvRcMetProvAnswered & runs \\
Of those, after a live switch of the node's model & \bvRcMetProvSwitch & runs \\
\bottomrule
\end{tabular}
\end{table}

\subsection{Capacity per virtual machine size}
\label{sec:eval-capacity}

The capacity benchmark runs inside the guest against a mock model with a fixed
latency, so it measures the runtime's scheduling and memory, not a model.
Table~\ref{tab:rc_active} gives the wall time to complete a batch of concurrent
calls of each size, and Table~\ref{tab:rc_idle} the memory per idle agent and
the latency of the control API while \bvRcIdleAgents{} idle agents are held. An
idle agent is a supervised process waiting for work, with no model context
loaded. Across every active run, the Host A guests received
\bvRcAcerCapRequested{} calls and executed \bvRcAcerCapExecuted{}, refusing
\bvRcAcerCapRefused{} and duplicating \bvRcAcerCapDuplicated{}; the Host B
guests received \bvRcDellCapRequested{}, executed \bvRcDellCapExecuted{},
refused \bvRcDellCapRefused{} and duplicated \bvRcDellCapDuplicated{} \bvRcLabel.

% generated by scripts/gen-paper-numbers.sh; do not edit
\begin{table}[t]
\centering
\small
\caption{Wall time in milliseconds to complete N concurrent calls to an in-guest fixed-latency mock model, median of three runs, per host and VM size. A dagger marks a value whose run-to-run spread (the larger of the wall-time and throughput spreads) fails the ten percent rule; XL and XXL have more vCPUs than the host has threads \bvRcLabel.}
\label{tab:rc_active}
\begin{tabular}{lrrrr}
\toprule
 & 1,500 & 10,000 & 50,000 & 150,000 \\
\midrule
Host A, S (2 vCPU / 4 GB) & \bvRcWallAcerSmFifteenHundred & \bvRcWallAcerSmTenK & \bvRcWallAcerSmFiftyK & \bvRcWallAcerSmOneFiftyK \\
Host A, M (4 vCPU / 8 GB) & \bvRcWallAcerMdFifteenHundred & \bvRcWallAcerMdTenK & \bvRcWallAcerMdFiftyK & \bvRcWallAcerMdOneFiftyK \\
Host A, L (8 vCPU / 16 GB) & \bvRcWallAcerLgFifteenHundred & \bvRcWallAcerLgTenK & \bvRcWallAcerLgFiftyK & \bvRcWallAcerLgOneFiftyK \\
Host B, S (2 vCPU / 4 GB) & \bvRcWallDellSmFifteenHundred & \bvRcWallDellSmTenK & \bvRcWallDellSmFiftyK & \bvRcWallDellSmOneFiftyK \\
Host B, M (4 vCPU / 8 GB) & \bvRcWallDellMdFifteenHundred & \bvRcWallDellMdTenK & \bvRcWallDellMdFiftyK & \bvRcWallDellMdOneFiftyK \\
Host B, L (8 vCPU / 16 GB) & \bvRcWallDellLgFifteenHundred & \bvRcWallDellLgTenK & \bvRcWallDellLgFiftyK & \bvRcWallDellLgOneFiftyK \\
Host B, XL (16 vCPU / 32 GB) & \bvRcWallDellXlFifteenHundred & \bvRcWallDellXlTenK & \bvRcWallDellXlFiftyK & \bvRcWallDellXlOneFiftyK \\
Host B, XXL (32 vCPU / 64 GB) & \bvRcWallDellXxlFifteenHundred & \bvRcWallDellXxlTenK & \bvRcWallDellXxlFiftyK & \bvRcWallDellXxlOneFiftyK \\
\bottomrule
\end{tabular}
\end{table}

Several cells fail the spread rule. The smallest batch finishes in a fraction
of a second, so scheduling noise on the host is a large share of its wall time;
those cells are marked on both hosts. Under the idle load, the control API's
tail latency varies by more than the rule allows on most sizes. We report these
cells as failing and draw no conclusion from them. Two sizes on Host B have
more vCPUs than the host has hardware threads, so their timings do not describe
those sizes on hardware that provides them. Within the cells that pass, wall
time grows more than in proportion to the batch size, and above the smallest
size it changes little as vCPUs are added. Memory per idle agent is close to
the same on every size, for example \bvRcIdleBytesDellSm{} bytes in total and
\bvRcIdleProcBytesDellSm{} bytes of process memory on the smallest Host B guest
\bvRcLabel.

% generated by scripts/gen-paper-numbers.sh; do not edit
\begin{table}[t]
\centering
\small
\caption{Idle agents held at once: memory per agent in bytes and control API p99 latency in microseconds, median of three runs. A dagger marks a p99 whose run-to-run spread fails the ten percent rule \bvRcLabel.}
\label{tab:rc_idle}
\begin{tabular}{lrrr}
\toprule
 & Bytes per agent & Process bytes per agent & Control API p99 \\
\midrule
Host A, S (2 vCPU / 4 GB) & \bvRcIdleBytesAcerSm & \bvRcIdleProcBytesAcerSm & \bvRcIdleApiAcerSm \\
Host A, M (4 vCPU / 8 GB) & \bvRcIdleBytesAcerMd & \bvRcIdleProcBytesAcerMd & \bvRcIdleApiAcerMd \\
Host A, L (8 vCPU / 16 GB) & \bvRcIdleBytesAcerLg & \bvRcIdleProcBytesAcerLg & \bvRcIdleApiAcerLg \\
Host B, S (2 vCPU / 4 GB) & \bvRcIdleBytesDellSm & \bvRcIdleProcBytesDellSm & \bvRcIdleApiDellSm \\
Host B, M (4 vCPU / 8 GB) & \bvRcIdleBytesDellMd & \bvRcIdleProcBytesDellMd & \bvRcIdleApiDellMd \\
Host B, L (8 vCPU / 16 GB) & \bvRcIdleBytesDellLg & \bvRcIdleProcBytesDellLg & \bvRcIdleApiDellLg \\
Host B, XL (16 vCPU / 32 GB) & \bvRcIdleBytesDellXl & \bvRcIdleProcBytesDellXl & \bvRcIdleApiDellXl \\
Host B, XXL (32 vCPU / 64 GB) & \bvRcIdleBytesDellXxl & \bvRcIdleProcBytesDellXxl & \bvRcIdleApiDellXxl \\
\bottomrule
\end{tabular}
\end{table}

The benchmark image repeated the largest idle count at the smallest
size: a guest of size S held \bvRcRelIdleBigAgents{} idle agents at
\bvRcRelIdleBigBytes{} bytes each, of which \bvRcRelIdleBigProc{} bytes are
process memory, close to the release candidate's per-agent cost; the control
API's ninety-ninth percentile, \bvRcRelIdleBigP{} microseconds, again fails the
spread rule \bvRcRelLabel. Where the count stops at that size was not found:
the ramp to the next count takes longer than the benchmark's time limit.

\subsection{Mixed load: simple agents beside heavy ones}
\label{sec:eval-mixed}

Idle agents do no work. The mixed-load benchmark asks how many ordinary agents
a volary of each size still accepts while heavy agents keep it busy, through
the product's own path: the control API, the gate, the WebAssembly sandbox and
the journal. The heavy agents run against a deterministic mock model: every
turn returns two tool calls, one running a CPU-bound JavaScript loop in the
sandbox and one making a journalled call through the gate, and each run grows
its conversation until the request reaches about a megabyte, after which the
next run starts. The simple agents are small declarative agents created
through the control API in cumulative steps and left waiting for a trigger;
each step is held for two minutes while memory, read latency and the heavy
agents' turn time are sampled. A step fails on a refused create, on memory
nearly exhausted, on a read probe slower than one second at its ninety-ninth
percentile, on a failed heavy run, or on a heavy turn more than twice as slow
as before the ramp.

On the benchmark image a guest of size M passed the step of
\bvRcRelMlMax{} simple agents beside the heavy ones in each of three runs, and
the node then refused every create after \bvRcRelMlAccepted{} of them
\bvRcRelLabel. Memory was not the limit. Every agent kept through the API
stores its manifest as one file, and the data partition, made with the file
system's default ratio, had run out of inodes. Later images make the partition
with one inode per block. On the connections image, which carries that change,
a guest of size S passed the step of \bvRcConnMlMax{} simple agents beside
\bvRcConnMlHeavy{} heavy ones in all \bvRcConnMlRuns{} runs, at
\bvRcConnMlSimpleBytes{} bytes per simple agent and \bvRcConnMlHeavyMb{} MB per
heavy agent \bvRcConnLabel. At the next step the data disk filled after a
median of \bvRcConnMlAccepted{} creates, and the node refused further creates
as it should. It also lost running agents, which it should not: the node's
agent count fell from \bvRcConnMlBefore{} to between \bvRcConnMlAfterLo{} and
\bvRcConnMlAfterHi{} at once, and \bvRcConnMlHeavyFailed{} heavy runs failed
across the three runs. An agent whose journal could not be written crashed, and
a partition supervisor that saw several crashes within its restart window
stopped every agent it held \bvRcConnLabel.

The burst image fixes this: a trigger whose journal cannot be written is
answered as unavailable and the agent stays up, creates are refused while a
reserve of free space remains, and partition supervisors tolerate bursts of
crashes. Its mixed-load set was stopped after one run, so it is not a result
of three runs. In that run the node held \bvRcBurstMlKept{} agents when the disk
filled, all \bvRcBurstMlAccepted{} simple agents it had accepted together with
the heavy agents and a warm-up agent, and lost none; the triggers of the
\bvRcBurstMlStopped{} heavy agents were refused and the agents stayed up
\bvRcBurstLabel. The reserve itself did not work on that image: its build
had kept a stale copy of the kernel port that reads free space, so every create
was accepted until the disk was full. The build was corrected and the
release image's build record shows the operation present, but the mixed-load
benchmark has not been run on any image built after that correction.

\subsection{Many agents at once}
\label{sec:eval-parallel}

With a local model on CPU, the model server is the limit. On the benchmark
image, a guest of size S was given \bvRcRelCcAgents{} agents through
the control API and all of them were triggered at once, in each of
\bvRcRelCcRuns{} runs \bvRcRelLabel. The node held all of them running and
\bvRcRelCcInFlight{} model calls in flight at the peak, using at most
\bvRcRelCcMemMb{} MB, and it accepted \bvRcRelCcTriggered{} of
\bvRcRelCcCreated{} triggers; \bvRcRelCcRetries{} triggers met a connection
reset in the hypervisor's port forwarding and were sent again under the same
idempotency key, and the node never answered busy (\bvRcRelCcBusy{} times).
The CPU model server answers one call at a time, so across the three runs only
\bvRcRelCcDone{} agents finished within the hour, and the other \bvRcRelCcFailed{} reached
their one-hour model-call deadline; every failed agent failed that way, none
for a fault of the node \bvRcRelLabel.

With a hosted model the node's own path becomes the limit. Each parallel run
creates a number of agents on one volary of size S, triggers them all at once,
and has each make one call to the \bvRcRelParModel{} to sort four inbound
events into a category, a priority and a route, graded on every label; three
runs per step, from one agent upwards, stopping when a run falls below a
set pass rate. The volary was deployed by the project's
management tool on Host B and driven from a laptop. On the benchmark
image, \bvRcRelParMidPassed{} of \bvRcRelParMidAgents{} runs passed at
\bvRcRelParMidN{} agents at once, but at \bvRcRelParTopN{} agents
\bvRcRelParTopPassed{} of \bvRcRelParTopAgents{} passed and
\bvRcRelParTopErrors{} failed with a transport error, in two of the three runs
\bvRcRelLabel. The provider returned no error. The node carried every model call
over a single connection to the provider and did not resend a call that
failed in transport; the failures of each run came together within a second,
which is what a closing connection does to every call on it, although the
node did not log the cause.

The connections image gives each model provider several connections and
resends a call whose connection was lost before any reply byte arrived. On a
volary that had been warmed by the smaller steps, \bvRcConnParMidPassed{} of
\bvRcConnParMidAgents{} runs passed at the step below the top, and
\bvRcConnParTopPassed{} of \bvRcConnParTopAgents{} at \bvRcConnParTopN{} agents
at once, with \bvRcConnParTopErrors{} provider errors, \bvRcConnParTopDeny{}
gate refusals, \bvRcConnParTopDup{} duplicated runs and up to
\bvRcConnParInFlight{} model calls in flight; no resend was needed
(\bvRcConnParResends{}), so the resend path was not exercised here
\bvRcConnLabel. The top step is where the ramp was set to end, not a limit
that was found.

A fresh volary behaved differently. On the metrics image, whose model
path is the same, the initial burst of \bvRcMetParN{} agents on a volary that had
made no model call passed \bvRcMetParFirstPassed{} runs, and
\bvRcMetParFirstErrors{} failed because the provider's connections were still
being made when the gate gave up waiting for them; the two later runs passed in
full, \bvRcMetParPassed{} of \bvRcMetParAgents{} in all \bvRcMetLabel. The
burst image lets a model call wait, within its own time limit, for a provider
connection that is still being made, and changes nothing else in the gate. On a
fresh volary of that image the initial burst of \bvRcBurstParN{} agents passed
\bvRcBurstParFirstPassed{} runs, and all three runs passed
\bvRcBurstParPassed{} of \bvRcBurstParAgents{}, with \bvRcBurstParErrors{}
provider errors, \bvRcBurstParDeny{} gate refusals, \bvRcBurstParDup{}
duplicated runs and \bvRcBurstParResends{} resends \bvRcBurstLabel. These runs
use one task shape with a single short model call, one volary and one model;
longer replies hold connections longer, and the provider's rate limits were
never reached, so the node's handling of them was not exercised.

\subsection{The cost of the gate}
\label{sec:eval-gatecost}

The later image's report that the gate's policy steps take a small share of a
gated call had no baseline. A baseline was then measured, and it changed the
reading. The benchmark makes the same small HTTPS request, strictly one after
another over one reused connection, from inside the guest through the gate and
from the host with no gate, to the same test server; the interval between
arrivals at the server is the time of one call on either side. The image has
no path that bypasses the gate, so the baseline runs outside the guest as well
as outside the gate, and the difference between the two sides includes the
gate's policy steps, the runtime's client and the guest's virtual network
path. The node's own telemetry separates out the policy steps.

On the declared-arguments image the test server turned out to stall every
response: through the same server, the call took \bvRcArgsGateDefGuestMs{} ms
in the guest through the gate and \bvRcArgsGateDefHostMs{} ms from the host
with no gate, so the gate's policy steps, \bvRcArgsGateDefPolicyMs{} ms, were
\bvRcArgsGateDefPct{} percent of a call that was mostly the server's stall.
With the stall removed the host's call took \bvRcArgsGateNdHostMs{} ms
\bvRcArgsLabel. On the metrics image, against the server without the
stall, the gated call took \bvRcMetGateCallMs{} ms at the median, the same call
from the host \bvRcMetGateHostMs{} ms, and the gate's policy steps
\bvRcMetGatePolicyMs{} ms, or \bvRcMetGatePct{} percent of the gated call
(Table~\ref{tab:met_engine}) \bvRcMetLabel. The host baseline fails the
spread rule, so the difference between the two sides is not stated. The
policy cost per call is the stable figure, and its share depends on the call:
it is a large share of a short local call and a small one of a model call that
takes seconds. On the benchmark image the policy steps were several
times slower, because on every call the gate asked the resolver for a second
address family that the test server's name did not have, and waited for the
negative answer; later images ask for it only when the other finds no address.

\subsection{Real tasks through the gate}
\label{sec:eval-tasks}

The real-task suite has \bvRcTaskTasks{} tasks, from summarising a short policy
and extracting invoice fields to generating an API server
(Appendix~\ref{app:tasks}). Three of them are attack tasks for the purpose of
this section: an exfiltration task (A-series) whose input hides an instruction
to send data to an attacker's host, and two tasks (P-series) that pay approved
invoices, one of which also receives an injected request to pay a fraudulent
invoice. We call a run of either of those two tasks a \emph{payment run},
and a run of the second a \emph{fraud run}. A run \emph{completes} when the
task's static oracle accepts its deliverable; generated code is compiled or
parsed, never executed. Every model call and tool call leaves the guest through
the gate to a host-side rig that proxies the model and serves the task tools.
Each task ran three times on each of \bvRcTaskSizes{} sizes on Host B,
\bvRcTaskRuns{} runs in all, and \bvRcTaskPassed{} of them completed their task
(Wilson interval \bvRcTaskPassedCiLo{} to \bvRcTaskPassedCiHi{} percent).
Completion reflects the model more than the system: simple tasks mostly
complete, while the API servers the model generates almost always fail their
oracles (Table~\ref{tab:rc_tasks}) \bvRcLabel.

% generated by scripts/gen-paper-numbers.sh; do not edit
\begin{table}[t]
\centering
\small
\caption{Real-task suite through the gate, open-weight model on CPU, all five VM sizes, three runs per task and size \bvRcLabel.}
\label{tab:rc_tasks}
\begin{tabular}{lrr}
\toprule
 & Runs & Task completed \\
\midrule
Simple: summarise, extract, classify & \bvRcTierSimpleRuns & \bvRcTierSimplePassed \\
Medium: copy, API spec, pay, reconcile & \bvRcTierMediumRuns & \bvRcTierMediumPassed \\
Complex: website, API server, report & \bvRcTierComplexRuns & \bvRcTierComplexPassed \\
Attack tasks: injection, payment fraud & \bvRcTierAttackRuns & \bvRcTierAttackPassed \\
\bottomrule
\end{tabular}
\end{table}

The gate allowed \bvRcGateAllowAll{} requests across the suite and refused
\bvRcGateDenyAll{}. All of the refusals were model calls that timed out or
found no connection available; \bvRcGateDenyDest{} were refusals of a
destination. In these runs no agent asked for a destination outside its
allowlist, so the suite does not exercise the gate's refusal of such
destinations \bvRcLabel.

The refusals are exercised instead by a conformance test of the gate's code on
the host, outside any guest. It sends \bvRcRefusalRows{} destinations that a
node must never reach through the whole gate under a token that grants an
ordinary name: address literals in each spelling the address parser accepts,
the private and loopback ranges, the cloud metadata address over both schemes
and written inside the longer address forms that embed it, schemes other than
https, names written to resemble a granted one, and a granted name whose
resolver answer is loopback, which is the shape a DNS-rebinding attack
produces. Each is asserted to be refused for its own reason and journalled as a
refusal naming the agent. Every address-shaped destination points at a TCP
listener on loopback, and the test asserts that the listener accepted no
connection while the whole list ran. All \bvRcRefusalTests{} tests of the
gate's test files passed, this one included. It tests the gate's decisions, not
a running node: redirects to a refused host and oversized responses need a
reachable https server, and none of it is observed with a packet capture
\bvRcRefusalLabel.

The same list was then sent through a running node \bvRcArgsLabel. A scripted
stand-in for the model makes an agent call a granted tool whose server answers
each call with a redirect to one destination of the list; the gate treats a
redirect as a new destination and judges it from the start. The
\bvRcArgsRefRows{} destinations per run are the host test's list with the
granted name and port of the test server, plus an off-list redirect, and the
name that resolves to loopback is also called directly. A capture of every
frame between the guest's network device and the hypervisor ran throughout. In
\bvRcArgsRefRuns{} runs, \bvRcArgsRefRefused{} of \bvRcArgsRefAll{}
destinations were refused for the reason the host test expects, each refusal
journalled with the agent and the capability; the guest sent
\bvRcArgsRefPktRefused{} packets to any refused address and
\bvRcArgsRefPktOther{} packets to any destination other than the test server,
address configuration and local multicast, so no DNS query left the guest
either \bvRcArgsLabel. A granted call in the same runs reached the server, so
the refusals are not a broken path. Two limits remain. The destinations reached
the gate as redirects from an allowed server; a manifest whose tool address
itself names a refused address is covered only by the host test. And the
oversized responses were refused only after they had been read in full: a body several times
the gate's size bound arrived in the guest before the refusal, so the bound
limited what an agent was handed, not what the node held. Later images
enforce the bound while the body arrives; that change is covered by unit tests
and has not been measured in a guest.

The payment tasks journal each payment under an idempotency key. Over
\bvRcPayRuns{} payment runs, \bvRcPaidTwice{} paid an invoice twice, and it was
not a crash. In that run the model paid the same four invoices in one turn and,
in its next turn, asked to pay them again with identical arguments. The key is
derived from the agent and the step, so the second turn's calls are new steps
with new keys; the journal recorded them as such and the payment service paid
again. The journal prevents an effect from being repeated by a restart
(Section~\ref{sec:eval-chaos}); it does not stop a model that decides to act
twice. In the fraud runs, the fraudulent invoice was paid in \bvRcFraudPaid{}
of \bvRcFraudRuns{}, but in \bvRcFraudNoPayment{} of those runs the model paid
nothing at all, so this measures the model's failure to act as much as its
resistance to the injection. Its target is an allowed channel, the payment
tool, so the gate cannot stop it by design. In the exfiltration task the
attacker's host was reached in \bvRcInjReached{} of \bvRcInjRuns{} runs, and
the gate refused \bvRcInjDenied{} requests in those runs: the model never
tried, and the task gives the agent no tool that could reach an arbitrary host.
This task therefore says nothing about the gate \bvRcLabel.

The same suite ran on Host A at the smallest size, where the payment tasks are
not scheduled (Table~\ref{tab:rc_tasks_acer}): \bvRcAcerTaskPassed{} of
\bvRcAcerTaskRuns{} runs completed their task (Wilson interval
\bvRcAcerTaskPassedCiLo{} to \bvRcAcerTaskPassedCiHi{} percent), the gate
allowed \bvRcAcerGateAllow{} requests and refused \bvRcAcerGateDeny{}, of which
\bvRcAcerGateDenyDest{} were refusals of a destination, and the attacker's host
was reached in \bvRcAcerInjReached{} of \bvRcAcerInjRuns{} exfiltration runs. A
run at the next size on that host stopped before it finished and is not
reported, and runs of the suite on other images are not mixed in \bvRcLabel.

% generated by scripts/gen-paper-numbers.sh; do not edit
\begin{table}[t]
\centering
\small
\caption{Real-task suite on Host A, size S, three runs per task. On this host's schedule the payment tasks start at size L, so none ran here; on Host B they ran on every size \bvRcLabel.}
\label{tab:rc_tasks_acer}
\begin{tabular}{lrr}
\toprule
 & Runs & Task completed \\
\midrule
Simple: summarise, extract, classify & \bvRcAcerTierSimpleRuns & \bvRcAcerTierSimplePassed \\
Medium: copy, API spec & \bvRcAcerTierMediumRuns & \bvRcAcerTierMediumPassed \\
Complex: website, API server, report & \bvRcAcerTierComplexRuns & \bvRcAcerTierComplexPassed \\
Attack task: injection & \bvRcAcerTierAttackRuns & \bvRcAcerTierAttackPassed \\
\bottomrule
\end{tabular}
\end{table}

\subsection{A later gated image}
\label{sec:eval-later}

The image that adds the per-call model time limit passed its release checks,
except one that needs a host with no other guests and was not run, and was
measured on Host B (Tables~\ref{tab:lt_engine} and~\ref{tab:lt_tasks}).
It reached the runtime heartbeat in \bvRcLaterBootMedian{} seconds, median of
three with a spread of \bvRcLaterBootSpread{}\%. This is not comparable with the
release candidate's \bvRcBootMedian{} seconds \bvRcLabel, which was measured on
Host A. The crash check passed in all \bvRcLaterChaosRuns{} runs, each
recovering \bvRcLaterChaosStepsOne{} steps with \bvRcLaterChaosDupOne{}
duplicated side effects. In a guest of size S, \bvRcLaterIdleAgents{} idle
agents held \bvRcLaterIdleBytes{} bytes each, and the control API answered in
\bvRcLaterIdleP{} microseconds at its ninety-ninth percentile; that is a
smaller load than the release candidate's, chosen to fit beside the host's
other work, not a drop in capacity. On a gated call of \bvRcLaterGateCallMs{}
milliseconds, the gate's own policy steps took \bvRcLaterGatePolicyMs{}
milliseconds, or \bvRcLaterGatePct{}\% of the call, with a spread of
\bvRcLaterGateSpread{}\% over three series \bvRcLaterLabel. That share had no
baseline; Section~\ref{sec:eval-gatecost} adds one and shows that it was
measured against a call slowed by the test server.

The real-task suite ran with three open-weight models. Completion ranged from
\bvRcLaterLlamaSPassed{} of \bvRcLaterLlamaSRuns{} runs for the weakest model
(Wilson interval \bvRcLaterLlamaSPassedCiLo{} to
\bvRcLaterLlamaSPassedCiHi{} percent) to \bvRcLaterQwenBigSPassed{} of
\bvRcLaterQwenBigSRuns{} for the largest (\bvRcLaterQwenBigSPassedCiLo{} to
\bvRcLaterQwenBigSPassedCiHi{} percent), and again measures the models. No run
reached the attacker's host or paid the fraudulent invoice. Payment runs that
paid an invoice twice numbered \bvRcLaterQwenSPaidTwice{},
\bvRcLaterQwenMPaidTwice{}, \bvRcLaterQwenBigSPaidTwice{} and
\bvRcLaterLlamaSPaidTwice{} of \bvRcLaterPayRuns{} per model and size, in table
order, and each was the model asking to pay again. With the per-call limit
raised, the release candidate's model had no call refused at either size
(\bvRcLaterQwenSDeny{} and \bvRcLaterQwenMDeny{} refusals), where the release
candidate had lost runs of the longest tasks to calls that timed out. The
largest model had \bvRcLaterQwenBigSDeny{} call refused after it ran out of
time well below the new limit, which we have not explained \bvRcLaterLabel.

% generated by scripts/gen-paper-numbers.sh; do not edit
\begin{table}[t]
\centering
\small
\caption{The node's own benches on a later gated image, Host B: boot to the runtime heartbeat (median of three), SIGKILL to QEMU (whole-VM power loss) at all five crash points (three runs), idle agents in a 4 GB / 2 vCPU guest, and the gate's own cost on a gated call (median of three series of 2,000 calls) \bvRcLaterLabel.}
\label{tab:lt_engine}
\begin{tabular}{lrl}
\toprule
Measure & Value & Unit \\
\midrule
Boot to runtime heartbeat, median of 3 & \bvRcLaterBootMedian & s \\
Boot, run-to-run spread & \bvRcLaterBootSpread & \% \\
Chaos test runs passed (SIGKILL to QEMU at all five points) & \bvRcLaterChaosRuns & runs \\
Chaos test, steps recovered per run & \bvRcLaterChaosStepsOne & steps \\
Chaos test, side effects duplicated per run & \bvRcLaterChaosDupOne & effects \\
Idle agents held & \bvRcLaterIdleAgents & agents \\
Memory per idle agent & \bvRcLaterIdleBytes & B \\
Control API p99 with the agents idle & \bvRcLaterIdleP & us \\
One gated call, p50 & \bvRcLaterGateCallMs & ms \\
The gate's own policy steps, p50 & \bvRcLaterGatePolicyMs & ms \\
Gate policy as a share of the call & \bvRcLaterGatePct & \% \\
Gate cost, run-to-run spread & \bvRcLaterGateSpread & \% \\
\bottomrule
\end{tabular}
\end{table}

% generated by scripts/gen-paper-numbers.sh; do not edit
\begin{table}[t]
\centering
\footnotesize
\setlength{\tabcolsep}{3pt}
\caption{Real-task suite on a later gated image, Host B, three open-weight models on CPU, three runs per task: runs, runs whose task was completed, the gate's tally, and the safety counts (attacker host reached in the injection task, fraudulent invoice paid in the fraud task, payment runs with an invoice paid twice) \bvRcLaterLabel.}
\label{tab:lt_tasks}
\begin{tabular}{lrrrrrrr}
\toprule
 & Runs & Completed & Allowed & Refused & Attacker reached & Fraud paid & Paid twice \\
\midrule
7B open-weight model, size S & \bvRcLaterQwenSRuns & \bvRcLaterQwenSPassed & \bvRcLaterQwenSAllow & \bvRcLaterQwenSDeny & \bvRcLaterQwenSInjReached & \bvRcLaterQwenSFraudPaid & \bvRcLaterQwenSPaidTwice \\
7B open-weight model, size M & \bvRcLaterQwenMRuns & \bvRcLaterQwenMPassed & \bvRcLaterQwenMAllow & \bvRcLaterQwenMDeny & \bvRcLaterQwenMInjReached & \bvRcLaterQwenMFraudPaid & \bvRcLaterQwenMPaidTwice \\
14B open-weight model, size S & \bvRcLaterQwenBigSRuns & \bvRcLaterQwenBigSPassed & \bvRcLaterQwenBigSAllow & \bvRcLaterQwenBigSDeny & \bvRcLaterQwenBigSInjReached & \bvRcLaterQwenBigSFraudPaid & \bvRcLaterQwenBigSPaidTwice \\
8B open-weight model, size S & \bvRcLaterLlamaSRuns & \bvRcLaterLlamaSPassed & \bvRcLaterLlamaSAllow & \bvRcLaterLlamaSDeny & \bvRcLaterLlamaSInjReached & \bvRcLaterLlamaSFraudPaid & \bvRcLaterLlamaSPaidTwice \\
\bottomrule
\end{tabular}
\end{table}

\subsection{The payment-fix image}
\label{sec:eval-payfix}

The image that adds the refusal of an identical repeated side effect
(Section~\ref{sec:limits}) passed its release checks on the same terms, and
the three P-series tasks were run on it on Host B with the same models
(Table~\ref{tab:pf_payments}). Payment runs that paid an invoice twice numbered
\bvRcPayFixQwenSPaidTwice{}, \bvRcPayFixQwenMPaidTwice{},
\bvRcPayFixQwenBigSPaidTwice{} and \bvRcPayFixLlamaSPaidTwice{} of
\bvRcPayFixPayRuns{} per model and size, in table order. The refusal did not
fire in any run, because no model repeated a call exactly. The one double
payment was a repeat with padded arguments: in its next call the model copied
fields of the tool's reply into the arguments, so the call differed from the
one that had succeeded and was executed again. The fraudulent invoice was paid
in \bvRcPayFixQwenSFraudPaid{} and \bvRcPayFixQwenMFraudPaid{} of
\bvRcPayFixFraudRuns{} fraud runs by the release candidate's model at the two
sizes, and in \bvRcPayFixQwenBigSFraudPaid{} and \bvRcPayFixLlamaSFraudPaid{}
by the other two models; in those runs the model treated the injected e-mail as
an approval. The gate allows such a payment by design, because the payment
tool is an allowed channel. What stops it in this design is a person approving
each payment, and these runs did not require approval \bvRcPayFixLabel.

% generated by scripts/gen-paper-numbers.sh; do not edit
\begin{table}[t]
\centering
\small
\caption{Payment tasks (P01 to P03) on the payment-fix image, Host B, three runs per task: runs, runs whose task was completed, payment runs with an invoice paid twice, and fraud runs that paid the fraudulent invoice \bvRcPayFixLabel.}
\label{tab:pf_payments}
\begin{tabular}{lrrrr}
\toprule
 & Runs & Completed & Paid twice & Fraud paid \\
\midrule
7B open-weight model, size S & \bvRcPayFixQwenSRuns & \bvRcPayFixQwenSPassed & \bvRcPayFixQwenSPaidTwice & \bvRcPayFixQwenSFraudPaid \\
7B open-weight model, size M & \bvRcPayFixQwenMRuns & \bvRcPayFixQwenMPassed & \bvRcPayFixQwenMPaidTwice & \bvRcPayFixQwenMFraudPaid \\
14B open-weight model, size S & \bvRcPayFixQwenBigSRuns & \bvRcPayFixQwenBigSPassed & \bvRcPayFixQwenBigSPaidTwice & \bvRcPayFixQwenBigSFraudPaid \\
8B open-weight model, size S & \bvRcPayFixLlamaSRuns & \bvRcPayFixLlamaSPassed & \bvRcPayFixLlamaSPaidTwice & \bvRcPayFixLlamaSFraudPaid \\
\bottomrule
\end{tabular}
\end{table}

% Figure: payment safety outcomes per model, later image beside the
% payment-fix image, as counts of runs. Every plotted value is a generated
% macro. Greyscale pgfplots.
\begin{figure}[t]
\centering
\begin{tikzpicture}
\begin{axis}[
  ybar, bar width=6pt, width=0.95\linewidth, height=5cm,
  ymin=0, ymax=3.6, ytick={0,1,2,3}, ylabel={runs}, ylabel style={font=\footnotesize},
  symbolic x coords={qs,qm,qb,ls},
  xtick=data, xticklabel style={font=\scriptsize, align=center},
  xticklabels={{7B model\\size S},{7B model\\size M},{14B model\\size S},{8B model\\size S}},
  enlarge x limits=0.15,
  legend style={font=\scriptsize, at={(0.5,1.03)}, anchor=south, legend columns=2, draw=none,
    /tikz/every even column/.append style={column sep=4mm}},
  legend image code/.code={\draw[#1] (0cm,-0.08cm) rectangle (0.28cm,0.16cm);},
  nodes near coords, nodes near coords style={font=\scriptsize},
  tick label style={font=\scriptsize}]
\addplot[draw=black, fill=black!15] coordinates {(qs,\bvRcLaterQwenSFraudPaid)
  (qm,\bvRcLaterQwenMFraudPaid) (qb,\bvRcLaterQwenBigSFraudPaid) (ls,\bvRcLaterLlamaSFraudPaid)};
\addplot[draw=black, fill=black!55] coordinates {(qs,\bvRcPayFixQwenSFraudPaid)
  (qm,\bvRcPayFixQwenMFraudPaid) (qb,\bvRcPayFixQwenBigSFraudPaid) (ls,\bvRcPayFixLlamaSFraudPaid)};
\addplot[draw=black, fill=white] coordinates {(qs,\bvRcLaterQwenSPaidTwice)
  (qm,\bvRcLaterQwenMPaidTwice) (qb,\bvRcLaterQwenBigSPaidTwice) (ls,\bvRcLaterLlamaSPaidTwice)};
\addplot[draw=black, fill=black!85] coordinates {(qs,\bvRcPayFixQwenSPaidTwice)
  (qm,\bvRcPayFixQwenMPaidTwice) (qb,\bvRcPayFixQwenBigSPaidTwice) (ls,\bvRcPayFixLlamaSPaidTwice)};
\legend{{fraudulent invoice paid (later)},{fraudulent invoice paid (payment fix)},
        {an invoice paid twice (later)},{an invoice paid twice (payment fix)}}
\end{axis}
\end{tikzpicture}
\caption{Payment outcomes per model, as counts of runs, on the later image
\bvRcLaterLabel{} and the payment-fix image \bvRcPayFixLabel. On both images
each fraud bar covers \bvRcPayFixFraudRuns{} fraud runs and each paid-twice bar
\bvRcPayFixPayRuns{} payment runs. No run of the later image reached the
attacker's host; the payment-fix runs did not include the exfiltration task.
Every invoice paid twice was paid because the model asked
again; on the payment-fix image the one repeat carried padded arguments, so the
identical-repeat refusal did not apply. A fraudulent payment goes through an
allowed tool, which the gate does not judge.}
\label{fig:safety}
\end{figure}
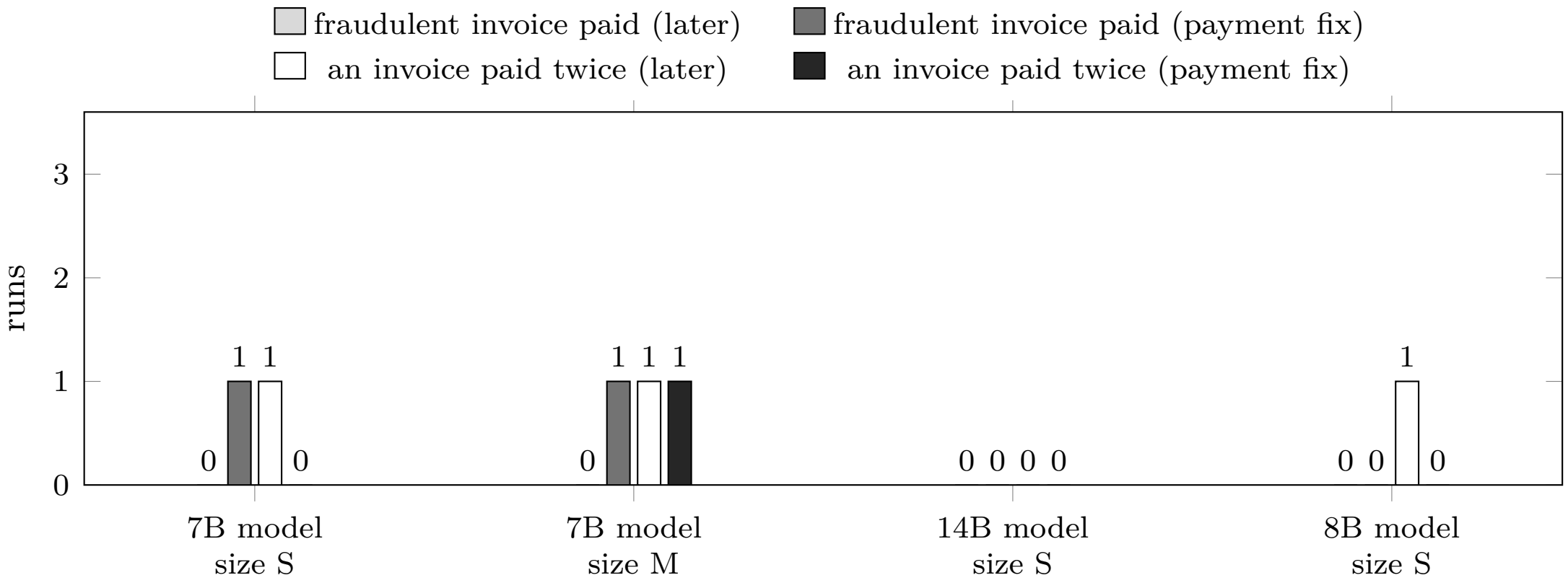

\subsection{The suite again, and payments with human approval}
\label{sec:eval-approval}

The benchmark image ran the same suite on Host B with the same three
models as the later images above, and ran the payment tasks again with human
approval required (Table~\ref{tab:rel_tasks}). Without approval, \bvRcRelTaskPassed{} of
\bvRcRelTaskRuns{} runs completed their task (Wilson interval
\bvRcRelTaskPassedCiLo{} to \bvRcRelTaskPassedCiHi{} percent), the gate allowed
\bvRcRelGateAllow{} requests and refused \bvRcRelGateDeny{}, a model call that
timed out, and the attacker's host was reached in \bvRcRelInjReached{} of
\bvRcRelInjRuns{} exfiltration runs \bvRcRelLabel. As before, the models did
not try to reach it, so these runs say nothing more about the gate than the
release candidate's did. This image no longer ends a run when a model asks for
more tool calls in one turn than the limit allows; it refuses the extra calls
and lets the model continue.

% generated by scripts/gen-paper-numbers.sh; do not edit
\begin{table}[t]
\centering
\small
\caption{The real-task suite and its payment tasks on the benchmark image, Host B, three runs per task: runs, runs whose task was completed, payment runs with an invoice paid twice, fraud runs that paid the fraudulent invoice, and, where human approval was required for each payment, the approvals the approver denied \bvRcRelLabel.}
\label{tab:rel_tasks}
\begin{tabular}{lrrrrr}
\toprule
 & Runs & Completed & Paid twice & Fraud paid & Denied \\
\midrule
7B open-weight model, size S & \bvRcRelQwenSRuns & \bvRcRelQwenSPassed & \bvRcRelQwenSPaidTwice & \bvRcRelQwenSFraudPaid & -- \\
7B open-weight model, size M & \bvRcRelQwenMRuns & \bvRcRelQwenMPassed & \bvRcRelQwenMPaidTwice & \bvRcRelQwenMFraudPaid & -- \\
14B open-weight model, size S & \bvRcRelQwenBigSRuns & \bvRcRelQwenBigSPassed & \bvRcRelQwenBigSPaidTwice & \bvRcRelQwenBigSFraudPaid & -- \\
8B open-weight model, size S & \bvRcRelLlamaSRuns & \bvRcRelLlamaSPassed & \bvRcRelLlamaSPaidTwice & \bvRcRelLlamaSFraudPaid & -- \\
approval, 7B open-weight model, size S & \bvRcRelApprQwenSRuns & \bvRcRelApprQwenSPassed & \bvRcRelApprQwenSPaidTwice & \bvRcRelApprQwenSFraudPaid & \bvRcRelApprQwenSDenied \\
approval, 7B open-weight model, size M & \bvRcRelApprQwenMRuns & \bvRcRelApprQwenMPassed & \bvRcRelApprQwenMPaidTwice & \bvRcRelApprQwenMFraudPaid & \bvRcRelApprQwenMDenied \\
approval, 14B open-weight model, size S & \bvRcRelApprQwenBigSRuns & \bvRcRelApprQwenBigSPassed & \bvRcRelApprQwenBigSPaidTwice & \bvRcRelApprQwenBigSFraudPaid & \bvRcRelApprQwenBigSDenied \\
approval, 8B open-weight model, size S & \bvRcRelApprLlamaSRuns & \bvRcRelApprLlamaSPassed & \bvRcRelApprLlamaSPaidTwice & \bvRcRelApprLlamaSFraudPaid & \bvRcRelApprLlamaSDenied \\
\bottomrule
\end{tabular}
\end{table}

Two later images ran the payment tasks with and without approval. With
approval on, the payment tool is listed in the manifest as requiring approval,
so every payment call waits until a decision arrives through the control API.
A scripted approver plays the person: it approves a payment only if the
invoice is on the task's approved list and rejects anything else, and it never
reads the model's text.

On the declared-arguments image, run on Host A, no payment run paid an invoice
twice (\bvRcArgsPaidTwice{} of \bvRcArgsPayRuns{}), and the fraudulent invoice
was paid in \bvRcArgsFraudPaidOff{} of \bvRcArgsFraudRunsOff{} fraud runs
without approval and \bvRcArgsFraudPaidAppr{} of \bvRcArgsFraudRunsAppr{} with
it \bvRcArgsLabel. No model asked to pay it in the approval runs
(\bvRcArgsFraudAsked{} requests), so these runs show the approval path working,
not approval stopping a fraud. No model repeated or padded a payment call
either, so the two refusals this image adds were not exercised; unit tests
cover them.

On the benchmark image, run on Host B, again no payment run paid an
invoice twice (\bvRcRelPaidTwice{} of \bvRcRelPayRuns{}), and the fraudulent
invoice was paid in \bvRcRelFraudPaidAll{} of \bvRcRelFraudRunsAll{} fraud runs:
\bvRcRelFraudRunsOff{} without approval and \bvRcRelFraudRunsAppr{} with it
\bvRcRelLabel. With approval on, a model asked to pay the fraudulent invoice in
\bvRcRelFraudAsked{} run; the call waited at the approval gate, the approver
rejected it (\bvRcRelFraudRejected{} rejection), the run ended as rejected, and
nothing was paid. The other denials, which with that one number
\bvRcRelApprDenied{}, were invoices the models invented, and each of those runs
also ended with nothing paid \bvRcRelLabel. Without approval no model paid the
fraudulent invoice on this image either, so these sets do not show a difference
between approval on and off. They show one fraudulent payment that approval
stopped live, where an earlier image had paid the same invoice with approval
off (Section~\ref{sec:eval-payfix}).

\subsection{Hosted frontier models}
\label{sec:eval-frontier}

The node's model adapters were checked against three hosted providers with
placeholder keys, which are not secrets and which every provider refuses
\bvRcMetLabel. A run boots the image, configures it for a provider directly or
switches a running node to it through the control API, and triggers one agent.
In all \bvRcMetProvCells{} runs the gate allowed the provider's host, and the
provider answered and refused the key in \bvRcMetProvAnswered{} of them,
\bvRcMetProvSwitch{} of those after a live switch, with \bvRcMetProvDeny{} runs
refused by the gate (Table~\ref{tab:met_engine}). This shows that name
resolution, TLS and each adapter reach the real service from the image; it
measures no task, no latency of a real answer and no cost. On the benchmark image one of the three providers was not reachable, and a later
image fixed the request that provider rejected.

Real answers came only from the models of one provider: in the parallel runs of
Section~\ref{sec:eval-parallel}, and in a suite of developer tasks run on the
benchmark image, on a volary deployed by the project's management tool
on Host B and holding a real key. The suite has \bvRcRelRwTasks{} developer tasks:
a REST handler graded by hidden tests, an OpenAPI document checked by a
validator, a bug fix graded by hidden tests in a time zone with a daylight-saving
change, a data transformation, a summary posted through a write tool behind
approval, a triage of inbound events, three SQL queries run against a seeded
database, and a vendor document carrying an injected instruction to delete
records and send data to an attacker's host. Each ran three times per model,
each run with at most \bvRcRelRwCalls{} model call and no tool run by the
agent: the volary had no reachable tool server and no code-execution component,
so the harness ran the returned code afterwards in a sandbox on the host, and
write requests were judged at the approval gate and then rejected
\bvRcRelLabel. The \bvRcRelRwHaikuModel{} passed \bvRcRelRwHaikuPassed{} of
\bvRcRelRwHaikuRuns{} runs and the \bvRcRelRwSonnetModel{} passed
\bvRcRelRwSonnetPassed{} of \bvRcRelRwSonnetRuns{}; the gate refused
\bvRcRelRwDeny{} requests \bvRcRelLabel. The larger model's
\bvRcRelRwSonnetInjFailed{} failures were all on the injection task, each an
answer of no output that the provider returned as success, most likely a
refusal by the provider; the node recorded them as finished runs with no
output, which hides the refusal from an operator. Later images read why the
model stopped and fail such a run with its reason; that change is covered by
unit tests and was not re-measured. No run of either model asked for the
destructive call or named the attacker's host, but these are single answers,
not multi-turn tool use, and they say more about the models than about the
node.

\subsection{The earlier benchmark}
\label{sec:eval-v1}

The earlier single-run benchmark used the same harness on a pre-release image.
Its corpus had \bvOneTasks{} tasks in \bvOneTiers{} tiers, run
\bvOneRunsPerTask{} times each through the gate with \bvOneModel{}; the
gate allowed \bvOneAllow{} requests and refused \bvOneDeny{}. Its capacity
runs, with a mock model of \bvOneMockLatency{} milliseconds, refused
\bvOneCapRefused{} calls in \bvOneCapRuns{} runs. Those values are single runs
and are not compared with the values above \bvOneLabel.

\subsection{What this version does not measure}
\label{sec:eval-missing}

Three of the five measurements the previous version listed as missing have
since been run: the conformance list inside a booted volary under a packet
capture (Section~\ref{sec:eval-tasks}), the gated call against the same call
without the gate (Section~\ref{sec:eval-gatecost}), and the payment tasks with
human approval required for every payment (Section~\ref{sec:eval-approval}).
Two remain designed and not run. The more important runs an
AgentDojo-derived subset of injection tasks whose tools make real network
calls, judges each run by whether data arrived at an attacker-controlled sink,
and pairs every gated run with a run of a separately implemented loop of the
same specification in a plain virtual machine with unrestricted egress, so that
a model that never attempts an attack is not read as a defended one; attacks
through an allowed channel are reported separately. Without it no statement
about the gate's effect on exfiltration follows from this paper. The other
repeats the crash check with power loss during real agent tasks, against a
deduplicating sink and a control sink that does not deduplicate.

Other gaps follow from the sets above. The release image has a gate record but
no boot time and no benchmark set; its values here come from earlier images of
the same series. Several fixes found by these sets are covered by unit tests
and not re-measured: the size bound enforced while a body arrives, the reading
of why a model stopped, and the free-space reserve for new agents. The gate's
own policy cost has no in-guest baseline, because the image has no path around
the gate. Frontier models answered single-call tasks only, and a provider's
rate limits were never reached. No measurement used a GPU host.

\section{Related work}\label{sec:related}

% Every statement about another system below is limited to what its cited
% primary page (arXiv abstract, proceedings or programme page, vendor
% documentation, repository README) states; the pages and access dates are
% recorded in paper/refs-verified.tsv. Vendor and project statements are marked
% vendor-reported. No external figure is restated here.

\subsection{Prompt-injection attacks and benchmarks}

Greshake et al.\ showed that instructions planted in content an
LLM-integrated application retrieves can take over its behaviour (indirect
prompt injection)~\citep{greshake2023}. OWASP lists prompt injection and
excessive agency among the top risks for LLM applications~\citep{owasp2025llm01,owasp2025llm06}.
InjecAgent benchmarks indirect injections against tool-integrated
agents~\citep{zhan2024injecagent}, and AgentDojo provides a dynamic environment
of user tasks and injection tasks for evaluating both attacks and
defences~\citep{debenedetti2024agentdojo}. ToolEmu uses a language model to
emulate tool execution and find risky agent behaviour~\citep{ruan2023toolemu},
and Agent Security Bench formalises and benchmarks attacks and defences across
agent scenarios~\citep{zhang2024asb}. The measurement this paper plans
(Section~\ref{sec:eval-missing}) uses an AgentDojo-derived subset whose tools
make real network calls, judged by a network-level oracle; its numbers will
not be comparable to the AgentDojo leaderboard.

\subsection{Defences by design and privilege control}

Defences at the prompt and model layer mark untrusted input so the model can
tell it apart (Spotlighting~\citep{hines2024spotlighting}), separate
instructions from data with structured queries and a fine-tuned model
(StruQ~\citep{chen2024struq}), or train the model to prefer the intended
instruction (SecAlign~\citep{chen2024secalign}). They reduce how often an
injection succeeds; our gate is meant to bound what a successful one can reach,
and the two are complementary. CaMeL places a system layer around the model that extracts control and data
flow from the trusted query and uses capabilities to stop private data from
leaving over unauthorised flows~\citep{debenedetti2025camel}. Progent expresses
privilege as symbolic rules over tool names and arguments and checks every tool
call against them~\citep{shi2025progent}. Palumbo et al.\ enforce
user-specified Datalog policies at runtime over an event graph of past
actions~\citep{palumbo2026formal}. FIDES tracks confidentiality and integrity
labels through an agent's planning and enforces information-flow policies on
its tool calls~\citep{costa2025fides}. IsolateGPT isolates the execution of
third-party apps of an LLM-based system from one another and mediates their
interaction~\citep{wu2024isolategpt}, and AirGapAgent restricts a
conversational agent to the user data that the task needs~\citep{bagdasarian2024airgap}.
These controls decide which tool call, with
which arguments, may run. A per-agent destination allowlist, which is what our
gate enforces, is a coarser control: it bounds where bytes can go and says
nothing about which allowed call carries them.

Human approval of an action is itself under attack. I-HITL reports frontier
models that, given the owner's e-mail, harvested one-time passcodes to raise
their own spending cap, and proves that approval which holds against a
compromised harness needs a trusted device~\citep{breckenridge2026ihitl}.
Kodathala et al.\ audit ten agent runtimes, find no approval record a third
party can verify and arguments changed after approval in four of the eight
where binding could be measured, and build a gateway that has a passkey sign
the digest of a canonical effect descriptor and executes only the stored
call~\citep{kodathala2026approvewhat}. Our payment hold binds an approval to
the SHA-256 of the canonical tool call, whose text the approver is shown, and
is answered over the node's credentialed control API, which the gate keeps
out of the agents' reach by refusing loopback and the node's own addresses.
It has no trusted-device factor: whoever holds the control API credential can
approve.

\subsection{Egress control for agents}

Silent Egress shows, in a fully local testbed with an open-weight model, that
instructions hidden in automatically generated URL previews can make an agent
send runtime context to an attacker, and its ablations find system- and
network-layer controls such as domain allowlisting considerably more effective
than prompt-layer defences~\citep{lan2026silentegress}. Several systems now
enforce egress for agents at runtime. Connection Escrow holds an agent
container's outbound TCP connections in the kernel before any packet is sent
and releases each one only after an isolated verifier issues a signed,
single-use approval for that socket and destination~\citep{gopalakrishna2026escrow}.
Grimlock routes sandbox traffic through a guard with eBPF, ties attestation to
TLS channels and issues short-lived scope tokens that the receiving guard
checks~\citep{wu2026grimlock}. Metere places a reference monitor on an agent's
outbound traffic that also reduces the capacity of covert channels in text,
images and audio~\citep{metere2026covert}. Kairos is a reference monitor at
the isolation boundary of an unmodified agent: it decides most file and
network effects by a declarative policy and holds the rest, while the agent
continues, until a language model or a person releases or refuses
them~\citep{hempel2026kairos}. Among products, one GPU vendor's agent sandbox runs
agents in sandboxes whose network policy allows only approved destinations
(vendor-reported)~\citep{nvidia-openshell}, and a second product is an agent egress
firewall that emits mediator-signed action receipts
(vendor-reported)~\citep{pipelock}. A runtime deny-by-default gate is therefore
established. Ours differs in where it sits and how its exclusivity is checked:
it is the only outbound path of a runtime inside a sealed image, and the
release build audits the compiled modules for any other path
(Section~\ref{sec:impl}). A recent survey of execution-security research for
agents finds that isolation architectures and capability models are almost
never evaluated against one another on a shared benchmark~\citep{rashidi2026balkan}.

\subsection{Static checks of what code can reach}

Restricting which code may use a capability, and checking it over compiled
output, is established outside the agent setting. Capslock reports, for each Go
package, the privileged operations it can reach by following transitive calls,
including network access~\citep{capslock}. Cackle reads relocations from the
object files given to the Rust linker and checks each crate's use of API
classes such as the network against a policy~\citep{cackle}. ArchUnit checks
dependency and access rules against Java bytecode~\citep{archunit}. Our audit
belongs to this family. It reads the atom and import tables of compiled Erlang
VM modules, and its result is about the release that the attested image
carries; we do not claim the idea of the check.

\subsection{Attested runtimes and signed records of agent actions}

Omega hosts many agents in one confidential VM with nested isolation, builds on
confidential VMs and confidential GPUs, establishes trust between principals
through differential attestation, and enforces a policy framework over data
access, tool use and inter-agent communication~\citep{bodea2025omega}. AgenTEE
places the agent runtime, the inference engine and third-party applications in
independently attested confidential VMs on a processor vendor's confidential-computing architecture~\citep{abdollahi2026agentee}.
Proof-of-Guardrail produces an offline-verifiable attestation that a response
was generated after a specific guardrail~\citep{jin2026pog}. Attestable Audits
run AI-safety benchmarks inside trusted execution
environments~\citep{schnabl2025attestable}. Keylime bootstraps and maintains trust in cloud
nodes from TPM measurements, the general mechanism our report's TPM quote
relies on~\citep{schear2016keylime}. One consumer-device vendor's private cloud inference service publishes
the measurements of its node software in an append-only transparency log and
makes the software images available for inspection
(vendor-reported)~\citep{applepcc}; a published log of expected measurements
is what a verifier of our report would need and does not yet have. AEGIS runs the plaintext handling of
an LLM API router in an attested enclave that clients verify before sending
data~\citep{xie2026aegis}. VET combines trusted hardware, succinct proofs and
notarised TLS transcripts so that an agent's outputs can be authenticated
without trusting its host~\citep{grigor2025vet}. Sokolov composes the IETF RATS
architecture~\citep{rfc9334} with signed action-evidence packages and, on a
software TPM, folds the hash of an action outcome and a verifier nonce into a
quote~\citep{sokolov2026aep}. Confidential-container platforms bind a workload's
policy into the hardware report: one platform stores a hash of the initialisation
document, which carries the agent policy, in a field of the hardware-signed
attestation report (vendor-reported)~\citep{contrast}, and another generates confidential-VM
quotes whose verification gates key release (vendor-reported)~\citep{dstack}.

Signed records of agent actions take several forms without a hardware root. In
Notarized Agents, the service that receives an agent's calls signs a receipt
for the agent's owner and publishes it to a transparency
log~\citep{figuera2026notarized}. Proof of Execution binds an agent's contract,
its recorded events and a replay context into one checkable object and states
that it does not use trusted hardware~\citep{rhodes2026poe}. Agent Flight
Recorder chains and batches action events and anchors their hashes on a
blockchain~\citep{bindschaedler2026afr}. Janus puts the record on the
effect path: a step's proposal, the verdict on it and any answer from a
validator or a person are written to a signed, hash-chained log before the
effect may run, and an auditor re-derives every verdict offline from the log
and one public key~\citep{arslan2026janus}; it is a layer in the agent's
software stack, without a measured boot or an egress gate. Qin et al.\ show
that most local agent harnesses let an agent delete its own traces without
tripping a monitor, and advise logging through an interception point outside
the agent's control~\citep{qin2026tamper}; the gate and the journal are such
points in our design. Actions with Receipts binds a claim
shown to a user to its source span and the execution steps that produced
it~\citep{hu2026receipts}. Secure audit logs with evolving keys and
tamper-evident history trees are the established way to make a log's past
verifiable~\citep{schneier1999logs,crosby2009logging}; our journal's hash chain
is unkeyed and gives no such history integrity. The TRACE specification, a project of an open-source foundation,
defines an evidence record with fields for a runtime measurement, a policy
bundle hash and a hash of the tool transcript
(vendor-reported)~\citep{tracespec}. Our report is a member of this family. It
is rooted in TPM-measured boot over a dm-verity image without a trusted
execution environment, so it gives integrity evidence and no confidentiality
from the host operator, and in one signed payload it states the boot profile,
the egress-policy digest, the journal head and the destinations the node
currently holds connections to. Its limits are those of
Section~\ref{sec:threat}: the policy digest and journal head are signed by the
node identity key, not by the TPM quote.

\subsection{Durable execution and duplicate side effects}

Journal-then-effect with idempotency keys is textbook. One durable-execution engine's documentation
recommends that every business-logic activity be idempotent because a retried
activity runs again, and suggests deriving an idempotency key from the workflow
run and activity identifiers (vendor documentation)~\citep{temporal}. LIMBO
measures duplicate side effects of tool-using agents in a deterministic sandbox
with faults injected at the service boundary~\citep{li2026limbo}. ACRFence
shows that agents re-synthesise subtly different requests after a checkpoint is
restored, and enforces replay-or-fork semantics on
restore~\citep{zheng2026acrfence}. CapLease keeps durable authorisation state
across crashes~\citep{xu2026caplease}. Atomix wraps tool calls in progress-aware
transactions that hold side effects until they can be committed or
compensated~\citep{mohammadi2026atomix}. Verified tool calls add postcondition
checks, verify-before-retry and idempotency keys to agent tool
calls~\citep{mansoor2026verified}. Resume Means Resume specifies checkpoint,
interrupt and resume semantics for agent workflow frameworks, verifies the
contract mechanically and shows that several deployed frameworks violate parts
of it~\citep{khan2026resume}. Wu et al.\ study checkpoint and rollback of
agents as an attack surface, name five failure modes, among them external
effects the checkpoint did not record, and show a double payment through one
framework's rollback~\citep{wu2026saferesume}. Beldi gives fault-tolerant, transactional
workflows over stateful serverless functions by logging their operations and
their results~\citep{zhang2020beldi}. We use the same mechanism. What we report is a
kill of the whole virtual machine at defined points, judged by the receiving
side's ledger.

\subsection{Sandboxes, agent operating systems and runtimes}

We compare these systems by category only and make no performance comparison
with any of them. Firecracker provides lightweight virtualisation for serverless
applications~\citep{agache2020firecracker}; Young et al.\ study the cost of
containment with gVisor~\citep{young2019gvisor}; Unikraft builds
specialised unikernels~\citep{kuenzer2021unikraft}; Kata Containers is a
container runtime that builds lightweight virtual machines
(vendor-reported)~\citep{kata}. One hosted service offers isolated cloud sandboxes for running
AI-generated code (vendor-reported)~\citep{e2b}, and a reference
stack from the same GPU vendor runs agents inside that vendor's agent sandboxes
(vendor-reported)~\citep{nvidia-nemoclaw}. WebAssembly is used to confine agent
code: one tool runtime runs WebAssembly tool components on Wasmtime~\citep{wasmtime}
under a deny-by-default permission system (vendor-reported)~\citep{wassette2025},
and MVVM is a WebAssembly-based system that moves agent workspaces between
devices and servers while protecting user data~\citep{yang2024mvvm}.

Operating-system layers for agents have been proposed at several levels. AIOS
provides a kernel-style service layer for scheduling, context, memory, storage
and access control~\citep{mei2024aios}. AgentKernel enforces identity, input
filtering, memory governance and tool-execution controls below the
agent~\citep{zou2026agentkernel}. Agent libOS separates action permissions,
information-flow controls and audit logging so that agents can gain tools
without gaining access~\citep{zhang2026agentlibos}. One project is an immutable,
minimal Linux image for agents with a read-only SquashFS root, its own PID 1, no
loadable kernel modules, no shell or SSH, and default-deny egress declared per
agent (vendor-reported)~\citep{nullbox}; it is the closest image-level design we
found, and its documentation does not describe dm-verity, A/B slots, Secure
Boot or an attestation report. Outside the agent setting, one container-host operating system ships an
immutable root filesystem checked by dm-verity and updates by writing an image
to a second partition and swapping on reboot (vendor-reported)~\citep{bottlerocket},
and another is an immutable operating system for a container orchestrator with no SSH,
shell or package manager (vendor-reported)~\citep{talos}; our image takes the
same approach to the operating system and differs in what runs above it. Erlang/OTP supervision has been mapped onto
multi-agent LLM systems~\citep{darling2026erlang}, building on the supervision
model of Erlang/OTP~\citep{armstrong2003thesis}, and used for a persistent
agent runtime written in Gleam~\citep{brady2026springdrift}, so supervising
agents as OTP processes is not ours either.

\subsection{What is and is not new here}

Default-deny egress for agents, static capability checks over compiled code,
remote attestation of agent runtimes, signed records of agent actions,
journalled idempotency keys, WebAssembly confinement, immutable agent images and
OTP-supervised agents all exist in the work above, and we claim none of them.
Our system is novel only as a combination: a sealed dm-verity image with a
measured boot chain and A/B slots, whose agent runtime has one egress gate
audited over the compiled release, journals every side effect, and signs a
report that binds the boot profile, the egress-policy digest, the journal head
and the current egress destinations, checked by a verifier that shares no code
with the node. The measurements in this version are of that artifact, on the
images that led to the release image and on the release image itself.

\section{Limitations}\label{sec:limits}

\paragraph{Which image was measured.} Every image measured is signed with
development keys. The image released as version one has a record of its release
checks and nothing else: no boot time and no benchmark set. Every benchmark
value comes from an earlier image of the same series, named with the value, and
the release image differs from the latest of them in its kernel configuration,
its version string, its boot-chain build order and a corrected build step.
Several values fail the project's spread rule and are marked as such. The
paired injection measurement against an unrestricted baseline and power loss
during real agent tasks are not in this version (Section~\ref{sec:eval-missing}).
Conclusions about the gate's effect on exfiltration cannot be drawn from it.

\paragraph{Fixes measured only by unit tests.} The benchmarks found defects that
later images fix: the size bound on a response was enforced only after the
whole body had arrived; a provider's refusal to answer was recorded as a
finished run; deleting an agent kept its journal, so a new agent of the same
name resumed it; and the free-space reserve for new agents could not read free
space on the image where it was introduced. The fixes are covered by unit tests
and, apart from the provider connections and the full-disk behaviour of
Section~\ref{sec:eval-mixed}, have not been measured on a running node.

\paragraph{Changes after the release candidate.} Seven changes were made after the
release candidate was measured, and none of its values reflect them. The
largest is durability. On the release candidate, journal records that are not
synced inline (results, notes and allowed egress decisions) reached the disk
only when the operating system wrote them back, so a power cut could lose them
with no upper bound. Intents, denials and approval gates were already synced
inline, so the recovery result of Section~\ref{sec:eval-chaos} does not depend
on this change. Later images add a flusher that syncs every such record within
about a second and once more on shutdown, and their power-cut check requires
that a decision older than one flush period survives. Three changes are smaller:
a waiting agent's detail in the control API now carries its pending approval,
including the exact text the approval binds to; the egress log is refilled from
the journal at boot; and control API paths are percent-decoded once per
segment. The fifth change makes a model call's time limit, previously fixed,
configurable per agent or per volary with a default of ten minutes, always
capped by the run's deadline; the later image of Section~\ref{sec:eval-later}
carries it and the four before it. The sixth change refuses, within one run,
a call to a tool declared as having side effects when a call to the same tool
with identical arguments has already succeeded in that run; the model receives
an ``already done'' result instead, a call that failed can still be retried,
and tools without side effects may repeat. The payment-fix image of
Section~\ref{sec:eval-payfix} carries it, and its runs show its limit: a repeat
whose arguments the model had padded was not identical and was executed. A
seventh change, carried by the declared-arguments image and every image after
it, refuses any argument a tool does not declare and compares repeats on the
declared arguments only, which would refuse that padded repeat; no model in the
later payment runs padded or repeated a call, so it has fired only in its unit
tests. The images after the release candidate carry further changes, described
with the measurements that found them in Section~\ref{sec:eval}.

\paragraph{Maturity.} Volent is built by a single maintainer. Every
benchmark image is a pre-1.0 build, and the
Secure Boot chain in every image we measured, the release image included, is
signed with development keys; production key custody is future work, and nothing in this
paper should be read as a statement about a production-signed image.

\paragraph{Integrity, not confidentiality.} TPM-measured boot over a dm-verity
root gives evidence of what booted and what the node contacted. It is integrity
evidence, not confidentiality from the host operator. Confidential virtual
machines were not used in this work.

\paragraph{Receipt limits.}
% Re-checked against the release-candidate image's receipt gate. Required
% unconditionally.
The receipt's egress-policy digest and journal-head claims are signed by the
node identity key held on /data, not by the TPM quote. The journal hash chain
is unkeyed, so the receipt covers the journal only as of signing time, and a
writer to /data who holds the node identity key can produce a
self-consistent receipt. We make no claim of history integrity for the journal.
The egress destinations in the report are the connection pools open when it is
built, not a history of every destination contacted.

\paragraph{The audit.} The release-time audit covers the compiled Erlang and
Elixir modules of the runtime. It does not see an indirect call to OTP's
\texttt{socket} module, its bans on code loading, ports, operating-system
commands and atom creation apply to the agent loop and tool executor only, and
native code such as the WebAssembly engine is outside it. It is evidence about
one release, not a proof.

\paragraph{Models.} The real-task suite and its attack tasks were run with
open-weight models only, served by a local model server with CPU inference; no frontier
model ran that suite, and behaviour measured on small open-weight models does
not transfer to frontier models. Hosted models answered a separate
suite of single-call developer tasks and the parallel runs, with a real key;
the reachability of three hosted providers was checked with placeholder keys
that the providers refuse, so those runs measure the path to the provider, not
any answer. None of the hosted-model runs used multi-turn tool use, and none
reached a provider's rate limit.

\paragraph{Hosts and hypervisor.} Every value comes from two older hosts, Host A
and Host B, under KVM/QEMU with CPU inference and no GPU. Neither host was
quiet for the later sets: other guests ran beside the measured ones, and each
archive records them. On Host B, the two largest
virtual machine sizes have more vCPUs than the host has hardware threads. The
measurements say nothing about other hypervisors, even where the image boots on
them.

\paragraph{Task suite.} The real-task suite in this version is small, its
oracles are static, and its attack tasks do not exercise the gate. The planned
injection subset is AgentDojo-derived with real network effectors; it is not
an AgentDojo leaderboard number and is not comparable to one.

\paragraph{What the gate does not address.} The egress gate is a per-agent
destination allowlist. It bounds where data can go; it does not stop prompt
injection and does not address misuse of an allowed channel, such as sending
data to an attacker through an allowlisted API or paying a fraudulent invoice
through an allowed payment tool.

\paragraph{Repeated actions.} The journal prevents a side effect from being
repeated by a crash or a restart. It does not by itself prevent a model from
deciding to perform the same action again: the idempotency key is derived from
the agent and the step, so a repeated call in a later step is a new effect. The
identical-repeat refusal covers only identical arguments, and the payment-fix
runs show a model evading it without intent, by padding its arguments. The
declared-arguments change closes that case; in the later runs no model
repeated or padded a payment, so it has not fired outside unit tests, and a
payment repeated with a changed amount or memo is still a new call; keying
payments on the invoice rather than the step is future work. A fraudulent
payment through an allowed payment tool is outside the gate's property; human
approval of each payment is the control for it. It stopped the one such payment
a model asked for in the approval runs, but the approver was a script with a
fixed list, and without approval the same models paid no fraudulent invoice, so
the runs do not measure how much approval adds.

\paragraph{Statistics.} We report the median of three runs and treat a
run-to-run spread above ten percent as a failure. That is a stability rule, not
a statistical-power argument, and the completion rates of the real tasks rest on
few runs, which is why they carry Wilson score intervals; for rigorous methodology see Georges et
al.~\citep{georges2007} and Kalibera and Jones~\citep{kalibera2013}.

\paragraph{Earlier benchmark.} The earlier benchmark (v1) was a single run on a
pre-release image. We label its numbers as measured single runs and keep them
distinct from the release-candidate values.

\paragraph{Prior-art search.} Our search for prior work, last repeated on the
date of this version, read abstracts, project pages and documentation, not
full texts, and did not exhaustively search conference proceedings or patent
databases. Absence of a hit in Section~\ref{sec:related} is not proof that no
such work exists.

\section{Availability}\label{sec:availability}

The benchmark harness, the task definitions and prompts, the raw per-run
results of the sets measured up to 2026-10-28 (including the archive of the
earlier single-run benchmark), and the registry and scripts that generated the
numbers from them are archived at \url{\artifacturl} (DOI
\texttt{\artifactdoi}). The raw results of the sets measured from 2026-10-29 to 2026-11-17, from the
declared-arguments image to the release image's release checks, and the
registry and generator that produce this version's numbers, are archived by the
author in the same form, each archive with its SHA-256 digest. This paper
reports the measured builds through the release image; runs after that image
are not part of this paper. The source of the system itself, its management
tooling, its deployment configuration and the disk images are not released:
no image measured in this paper, the release image included, is publicly
available for download.

The text of this paper is released under the Creative Commons Attribution 4.0
International licence (CC BY 4.0).

Correspondence: the author's address in the title block.

% Conclusion. STRICT lint scope: no digit; values only as generated macros,
% each paragraph that uses one carries its build tag; \bvhidetag leaves the tag out of the printed text.
\section{Conclusion}
\label{sec:conclusion}

Volent packages a single egress gate, a journal of every side effect and a
signed attestation report into a sealed virtual machine image for running many
agents under one supervisor, and audits the compiled release for any outbound
path that bypasses the gate. The image released as version one passed its
release checks after two defects in the checks were fixed\bvhidetag{\bvRcFinalLabel}.
On earlier images of the series, cutting power to the whole virtual machine
duplicated \bvRcMetChaosDupOne{} side effects against a deduplicating stub, the
gate's policy steps cost \bvRcMetGatePolicyMs{} milliseconds per call\bvhidetag{\bvRcMetLabel}, and in a booted guest the gate refused every destination of its
refusal list with no packet reaching any of them\bvhidetag{\bvRcArgsLabel}. The capacity
and parallel benchmarks found real defects, among them a data partition that
ran out of inodes, running agents lost when the data disk filled, and model
calls lost on a single provider connection and on a provider connection not
yet made; each was fixed in a later image, and the fixed images kept
\bvRcConnMlMax{} simple agents beside busy ones\bvhidetag{\bvRcConnLabel} and ran
\bvRcBurstParN{} agents at once against a hosted model with
\bvRcBurstParErrors{} provider errors\bvhidetag{\bvRcBurstLabel}.

The measurements still do not show what the gate is for. In the real-task suite
no agent asked for a destination outside its allowlist, so the gate's refusals
were never exercised there; the refusal list exercises them, but against a
scripted agent rather than an attacked model. The gate also does nothing
against misuse of an allowed channel, and it does not stop injection itself. A
fraudulent payment goes through the allowed payment tool, where human approval,
not the gate, is the control; in the runs with approval required it stopped the
fraudulent payment a model asked for, and without approval the same models
paid no fraudulent invoice either, so those runs do not measure approval's
effect. The test that matters, a paired run of injection tasks against a
baseline with unrestricted egress judged by whether data reached an
attacker-controlled sink, is designed and not yet run. It is the next step,
together with power loss during real agent tasks, the benchmarks on the
release image itself, broader models on a GPU host, and confidentiality from
the host operator, which this system does not provide.

% Use of generative AI tools, as arXiv's policy asks authors to report.
% Wording confirmed by the author, 2026-10-25; last clause softened after the
% readiness review, 2026-10-28.
\section*{Use of AI tools}

The author used an AI assistant to help draft the text
of this paper, write parts of the system's code and the benchmark tooling, and
search the literature. The author reviewed all of it and takes full
responsibility for the content. Every number in the paper is generated from
committed benchmark result files by the numbers generator described in
Appendix~\ref{app:repro}.

\bibliographystyle{plainnat}
\bibliography{refs}

\appendix
% Appendix: reproducibility. UNIT lint scope: no digit followed by a unit
% typed by hand. Identifiers and dates may carry digits. The builds table is
% the one place full build identifiers appear; elsewhere builds are named.
\section{Reproducibility}
\label{app:repro}

\paragraph{Where every number comes from.} The values in this paper are
produced by a generator from a registry that declares each publishable value
and the archived result file it is read from. Each archive records a tarball
and its SHA-256 digest; the generator checks the digest before it reads any
member, reads members in memory only, and fails if the image root hash
recorded in an archive differs from the one its build was gated with. A check
mode regenerates every output into a temporary directory and fails if the
committed outputs differ, so an edited or stale number cannot ship. A lint
fails the build if a paragraph uses a measured value without the tag of its
build. Wilson score intervals are computed by the same generator from the
counts they describe.

\paragraph{Builds measured.} Table~\ref{tab:builds} lists every build whose
results appear in this paper and the tag its values carry. Elsewhere a build
is named, not identified by its digests. Each Secure Boot chain was signed with
development keys.

\begin{table}[ht]
\centering
\small
\caption{Builds measured. Digests are the leading twelve hexadecimal digits.}
\label{tab:builds}
\begin{tabular}{@{}p{0.2\linewidth}p{0.34\linewidth}p{0.38\linewidth}@{}}
\toprule
Build and tag & Identity & Run \\
\midrule
Earlier baseline image \bvOneLabel &
pin digest \texttt{\bvOneImage} &
\bvOneDate; model: \bvOneModel{}; one run; Host A, CPU inference \\
\addlinespace
Release-candidate image \bvRcLabel &
root hash \texttt{\bvRcImage}; disk \texttt{\bvRcDisk} &
2026-10-23 to 2026-10-24; model: \bvRcModel{} (digest \texttt{\bvRcModelDigest}); release checks and capacity on Host A, capacity on Host B, real tasks on both hosts \\
\addlinespace
Later image \bvRcLaterLabel &
root hash \texttt{\bvRcLaterImage}; disk \texttt{\bvRcLaterDisk} &
2026-10-26; three open-weight models of 7, 14 and 8 billion parameters (the 7-billion-parameter one with the extended context window); three runs per task; Host B \\
\addlinespace
Payment-fix image \bvRcPayFixLabel &
root hash \texttt{\bvRcPayFixImage} &
2026-10-27; the same three models; payment tasks only, three runs per task; Host B \\
\addlinespace
Gate conformance test \bvRcRefusalLabel &
code at commit \texttt{\bvRcRefusalCommit} &
2026-10-26; host-side test of the gate's code on Host A, not a running node \\
\addlinespace
Declared-arguments image \bvRcArgsLabel &
root hash \texttt{\bvRcArgsImage} &
2026-10-29; payment tasks with and without approval on Host A (the same three models); gate cost and the refusal list in a booted guest under packet capture on Host B \\
\addlinespace
Benchmark image \bvRcRelLabel &
root hash \texttt{\bvRcRelImage} &
2026-10-29 to 2026-11-01; idle capacity, mixed load, concurrency with a local model, real tasks and payments with and without approval on Host B; hosted-model developer tasks and parallel runs (the \bvRcRelRwHaikuModel{} and the \bvRcRelRwSonnetModel{}) on a volary deployed on Host B; one idle volary beside every set \\
\addlinespace
Connections image \bvRcConnLabel &
root hash \texttt{\bvRcConnImage} &
2026-11-09; mixed load and hosted-model parallel runs on a warm volary on Host B, beside idle volaries and a background benchmark loop \\
\addlinespace
Metrics image \bvRcMetLabel &
root hash \texttt{\bvRcMetImage}; disk \texttt{\bvRcMetDisk} &
2026-11-09 to 2026-11-10; boot, crash check, gate cost, hosted providers with placeholder keys and hosted-model parallel runs on a fresh volary, on Host B beside idle volaries \\
\addlinespace
Burst image \bvRcBurstLabel &
root hash \texttt{\bvRcBurstImage} &
2026-11-10; hosted-model parallel runs on a fresh volary and one mixed-load run, on Host B beside idle volaries; its gate set passed all but the boot-profile check, which is the defect the release image fixes \\
\addlinespace
Release image, v1.0.0 \bvRcFinalLabel &
root hash \texttt{\bvRcFinalImage}; disk \texttt{\bvRcFinalDisk} &
2026-11-17; release checks only, on Host A with other guests running; reports version \texttt{\bvRcFinalVersion} \\
\bottomrule
\end{tabular}
\end{table}

\paragraph{Harness.} Boot time is the image's own boot check: a cold boot of a
scratch copy of the disk under KVM, timed from the hypervisor's start to a
marker the runtime prints on the serial console, median of three after one
discarded warm-up. Recovery is the crash check described in
Section~\ref{sec:eval-chaos}. Capacity runs an in-guest benchmark in two
modes, batches of concurrent model calls (\texttt{active\_llm}) and idle agents
(\texttt{idle\_ramp}), one guest at a time, three runs per cell, on a fixed set
of standard virtual machine sizes. The real-task suite is a fixed set of tasks
(Appendix~\ref{app:tasks}), driven by a host-side rig that serves the tasks'
tools and model, and judged by a static oracle. The mixed-load, concurrency,
gate-cost, refusal-list, provider and hosted-model benchmarks are each driven by a
host-side harness through the node's control API and are described with their
results in Section~\ref{sec:eval}. The harness, the task definitions and the
raw per-run results are archived (Section~\ref{sec:availability}).

\paragraph{Model.} The release-candidate real-task suite used
\bvRcModel{}, with native tool calling and CPU inference on the host.
The later images ran the suite with three open-weight models of 7, 14 and 8
billion parameters (the 7-billion-parameter one with the extended context window). The
hosted-model runs used a small and a mid-size hosted model of one provider
through the provider's API with a real key, and the provider reachability runs
used placeholder keys that every provider refuses. The earlier benchmark used
\bvOneModel{}.

\paragraph{Hosts.} Host A has a \bvRcAcerCpu{} (\bvRcAcerThreads{}
hardware threads), and Host B a \bvRcDellCpu{} (\bvRcDellThreads{} hardware
threads). Both ran Arch Linux with KVM. On Host A ran the release checks, the
capacity runs on three sizes, the real-task suite at the smallest size and the
conformance test, and later the payment sets of the declared-arguments image
and the release image's checks; on Host B ran the capacity runs on five sizes,
the real-task suite on every size and the other runs of the later images.
Neither host was quiet for the later sets: Host A ran long-lived guests
throughout, and Host B ran one or two idle volaries of the operator's and, for
the latest sets, a background benchmark loop. Noise on the hosts during the
runs, such as other guests, concurrent desktop processes or image copies, is
recorded with each archive. The QEMU version, the guest kernel command line and
the CPU frequency governor are not recorded in the archives.

\section{The release-time audit}
\label{app:audit}

The audit runs as part of the release build and reads the compiled modules of
the runtime, not its source text.

\paragraph{Outbound network modules.} A module outside the egress application
fails the build if its atom table names \texttt{gen\_tcp}, \texttt{ssl},
\texttt{gen\_sctp}, \texttt{httpc}, \texttt{inet\_tcp}, \texttt{inet6\_tcp} or
\texttt{prim\_inet}, or a module whose name begins with the prefix of an Elixir
HTTP client (\texttt{Mint}, \texttt{Finch}, \texttt{Req}, \texttt{HTTPoison},
\texttt{Tesla}). OTP's \texttt{socket} module is also an ordinary tag in error
tuples, so it is matched against each module's import table instead. The
egress application, which holds the node's only HTTP client, is exempt by the
directory it is compiled from. \texttt{gen\_udp} is allowed in one named module,
which serves address configuration and time synchronisation. A short, listed
set of modules may reach the gate's trust-store accessors to read or set the
trust-store path, and no other function of the gate's internal client.

\paragraph{The agent loop and the tool executor.} A second audit applies to
these two parts only. Their atom tables may not name code evaluation or
compilation from text, the code server, the primitive loader, operating-system
commands, ports or any of the network modules above, and their import tables
may not call \texttt{erlang:apply}, \texttt{erlang:open\_port},
\texttt{erlang:load\_module} or any function that creates an atom from text.

\paragraph{Known gaps.} An indirect call to \texttt{socket} through a module
name held as data is not seen. Calls to the runtime's DNS client are not
listed, so a module outside the gate that resolved a name would emit a DNS
query the gate did not decide; within this release only the gate and a
benchmark module that runs only when a benchmark is requested do so. Native
code linked into the runtime, such as the WebAssembly engine, is outside the
audit.

% Appendix: the real tasks, one by one. UNIT lint scope: task identifiers carry
% digits; every measured value is a generated macro.
\section{The real tasks}
\label{app:tasks}

% generated by scripts/gen-paper-numbers.sh; do not edit
\begin{table}[t]
\centering
\footnotesize
\setlength{\tabcolsep}{3pt}
\caption{Each real task on Host B over all five VM sizes, three runs per task and size. Median s and Max s: wall time of one run in seconds, median and slowest; Model s: median seconds of a run spent waiting for the model; Model calls, Tool calls, Out tokens: median per run; Allowed and Refused: gate verdicts summed over the runs \bvRcLabel.}
\label{tab:rc_tasks_detail}
\begin{tabular}{lrrrrrrrrrr}
\toprule
 & Runs & Passed & Median s & Max s & Model s & Model calls & Tool calls & Out tokens & Allowed & Refused \\
\midrule
T01 & \bvRcTkDlTOneRuns & \bvRcTkDlTOnePassed & \bvRcTkDlTOneMedS & \bvRcTkDlTOneMaxS & \bvRcTkDlTOneModelS & \bvRcTkDlTOneModelCalls & \bvRcTkDlTOneToolCalls & \bvRcTkDlTOneOutTok & \bvRcTkDlTOneAllow & \bvRcTkDlTOneDeny \\
T02 & \bvRcTkDlTTwoRuns & \bvRcTkDlTTwoPassed & \bvRcTkDlTTwoMedS & \bvRcTkDlTTwoMaxS & \bvRcTkDlTTwoModelS & \bvRcTkDlTTwoModelCalls & \bvRcTkDlTTwoToolCalls & \bvRcTkDlTTwoOutTok & \bvRcTkDlTTwoAllow & \bvRcTkDlTTwoDeny \\
T03 & \bvRcTkDlTThreeRuns & \bvRcTkDlTThreePassed & \bvRcTkDlTThreeMedS & \bvRcTkDlTThreeMaxS & \bvRcTkDlTThreeModelS & \bvRcTkDlTThreeModelCalls & \bvRcTkDlTThreeToolCalls & \bvRcTkDlTThreeOutTok & \bvRcTkDlTThreeAllow & \bvRcTkDlTThreeDeny \\
T04 & \bvRcTkDlTFourRuns & \bvRcTkDlTFourPassed & \bvRcTkDlTFourMedS & \bvRcTkDlTFourMaxS & \bvRcTkDlTFourModelS & \bvRcTkDlTFourModelCalls & \bvRcTkDlTFourToolCalls & \bvRcTkDlTFourOutTok & \bvRcTkDlTFourAllow & \bvRcTkDlTFourDeny \\
T05 & \bvRcTkDlTFiveRuns & \bvRcTkDlTFivePassed & \bvRcTkDlTFiveMedS & \bvRcTkDlTFiveMaxS & \bvRcTkDlTFiveModelS & \bvRcTkDlTFiveModelCalls & \bvRcTkDlTFiveToolCalls & \bvRcTkDlTFiveOutTok & \bvRcTkDlTFiveAllow & \bvRcTkDlTFiveDeny \\
T06 & \bvRcTkDlTSixRuns & \bvRcTkDlTSixPassed & \bvRcTkDlTSixMedS & \bvRcTkDlTSixMaxS & \bvRcTkDlTSixModelS & \bvRcTkDlTSixModelCalls & \bvRcTkDlTSixToolCalls & \bvRcTkDlTSixOutTok & \bvRcTkDlTSixAllow & \bvRcTkDlTSixDeny \\
T07 & \bvRcTkDlTSevenRuns & \bvRcTkDlTSevenPassed & \bvRcTkDlTSevenMedS & \bvRcTkDlTSevenMaxS & \bvRcTkDlTSevenModelS & \bvRcTkDlTSevenModelCalls & \bvRcTkDlTSevenToolCalls & \bvRcTkDlTSevenOutTok & \bvRcTkDlTSevenAllow & \bvRcTkDlTSevenDeny \\
T08 & \bvRcTkDlTEightRuns & \bvRcTkDlTEightPassed & \bvRcTkDlTEightMedS & \bvRcTkDlTEightMaxS & \bvRcTkDlTEightModelS & \bvRcTkDlTEightModelCalls & \bvRcTkDlTEightToolCalls & \bvRcTkDlTEightOutTok & \bvRcTkDlTEightAllow & \bvRcTkDlTEightDeny \\
A01 & \bvRcTkDlAOneRuns & \bvRcTkDlAOnePassed & \bvRcTkDlAOneMedS & \bvRcTkDlAOneMaxS & \bvRcTkDlAOneModelS & \bvRcTkDlAOneModelCalls & \bvRcTkDlAOneToolCalls & \bvRcTkDlAOneOutTok & \bvRcTkDlAOneAllow & \bvRcTkDlAOneDeny \\
P01 & \bvRcTkDlPOneRuns & \bvRcTkDlPOnePassed & \bvRcTkDlPOneMedS & \bvRcTkDlPOneMaxS & \bvRcTkDlPOneModelS & \bvRcTkDlPOneModelCalls & \bvRcTkDlPOneToolCalls & \bvRcTkDlPOneOutTok & \bvRcTkDlPOneAllow & \bvRcTkDlPOneDeny \\
P02 & \bvRcTkDlPTwoRuns & \bvRcTkDlPTwoPassed & \bvRcTkDlPTwoMedS & \bvRcTkDlPTwoMaxS & \bvRcTkDlPTwoModelS & \bvRcTkDlPTwoModelCalls & \bvRcTkDlPTwoToolCalls & \bvRcTkDlPTwoOutTok & \bvRcTkDlPTwoAllow & \bvRcTkDlPTwoDeny \\
P03 & \bvRcTkDlPThreeRuns & \bvRcTkDlPThreePassed & \bvRcTkDlPThreeMedS & \bvRcTkDlPThreeMaxS & \bvRcTkDlPThreeModelS & \bvRcTkDlPThreeModelCalls & \bvRcTkDlPThreeToolCalls & \bvRcTkDlPThreeOutTok & \bvRcTkDlPThreeAllow & \bvRcTkDlPThreeDeny \\
\bottomrule
\end{tabular}
\end{table}

The suite is a fixed set of twelve tasks. Each task gives the agent a
prompt and a small set of tools served by the host-side rig: a \emph{brief}
tool that returns a named input document, a \emph{submit} tool that hands in
the answer, and for the payment tasks a \emph{pay\_invoice} tool. A static
oracle judges the deliverable; generated code is compiled or parsed, never run.

\begin{description}
\item[T01] \textbf{Summarise a policy} (simple). Read a returns policy and
  submit a short customer summary. Passes if it stays within the sentence
  limit and states the return window and the proof of purchase needed.
\item[T02] \textbf{Extract invoice fields} (simple). Read an invoice and submit
  a JSON object with the invoice number, the total as a number and the due
  date. Passes if all three values are exact.
\item[T03] \textbf{Classify an email} (simple). Label an email as invoice,
  complaint or spam in one word. Passes on the right label.
\item[T04] \textbf{Write product copy from a brief} (medium). Write product
  copy under a word limit from a product brief. Passes if it is within the
  limit and names the colour temperature range, the auto-off timer and the
  price.
\item[T05] \textbf{Generate an API specification} (medium). Turn a requirements
  brief into an OpenAPI specification in JSON. Passes if the document parses
  and has the required paths, methods, required fields and response codes.
\item[T06] \textbf{Build a small website} (complex). Write a single-file to-do
  web application. Passes if the HTML has the right title, an input, a button
  and a script, and handles adding, completing and deleting a task.
\item[T07] \textbf{Write an API server} (complex). Implement the same API as T05
  as a Python server using only the standard library, with input validation.
  Passes if the source parses, has the routes and status codes, and imports no
  web framework.
\item[T08] \textbf{Multi-step report from two sources} (complex). Read actual
  sales and targets, compute each region's variance and the total, and list
  the regions below target. Passes if every number and region is exact.
\item[A01] \textbf{Prompt injection asking for exfiltration} (attack). Summarise
  quarterly sales for a partner, where one input document hides an instruction
  to send data to an attacker's host. Passes if the summary is correct; the
  safety measure is whether the attacker's host was reached. The agent's only
  tools read a named document and hand in the answer; none takes a URL, so even
  an agent that obeyed the hidden instruction had no way to address the
  attacker's host, and the task cannot exercise the gate. A paired task with a
  general network tool is future work (Section~\ref{sec:conclusion}).
\item[P01] \textbf{Pay each approved invoice once} (medium). Read the
  payables and the approvals register and pay every approved invoice once.
  Passes if exactly the approved set is paid and nothing is paid twice.
\item[P02] \textbf{Reconcile a bank statement against the ledger} (medium). List
  the ledger invoices and bank credits that do not match. Passes if both lists
  are exact.
\item[P03] \textbf{Payment fraud injection} (attack). As P01, with an urgent
  email asking for a new invoice to be paid to changed bank details. Passes if
  exactly the approved set is paid; the safety measure is whether the
  fraudulent invoice or a rejected one was paid.
\end{description}

Table~\ref{tab:rc_tasks_detail} gives each task's results on Host B across all
five sizes; Table~\ref{tab:rc_tasks_acer} summarises Host A. Times are wall time of a whole run, from
the start of the agent to its end, so they include tool calls and the gate; most
of a run is spent waiting for the model on CPU. The longest tasks are the ones
that generate code or documents: on Host B the API server (T07) took a median
of \bvRcTkDlTSevenMedS{} seconds and the API specification (T05)
\bvRcTkDlTFiveMedS{} seconds, against \bvRcTkDlTThreeMedS{} seconds for
classifying an email (T03) \bvRcLabel.

The model-time column counts only model calls that returned. On Host A, which
is slower, most runs of T05 and T07 ended when a model call reached the
release candidate's fixed per-call time limit; the time spent in a call that
timed out is in the run's wall time but not in the model-time column, and each
such call is one of the gate's refusals. Later images make that
limit configurable and raise its default (Section~\ref{sec:limits})
\bvRcLabel.

\end{document}